\documentclass{aa}  
\usepackage{natbib}
\bibpunct{(}{)}{;}{a}{}{,}
\usepackage{graphicx}
\usepackage{txfonts}
\usepackage{color}
\usepackage{hyperref}
\hypersetup{colorlinks=true,citecolor=blue,linkcolor=blue,filecolor=blue,urlcolor=blue}
\usepackage{orcidlink}
\usepackage{lipsum}
\usepackage{subcaption}
\usepackage{lscape}
\usepackage{placeins}
\usepackage{amsmath}
\usepackage{physics}
\usepackage{isotope}
\usepackage{cleveref}
\Crefname{equation}{Eq.}{Eqs.}
\Crefname{figure}{Fig.}{Figs.}
\usepackage{multirow}

\newcommand{\x}{\times}
\newcommand{\gsim}{\gtrsim}
\newcommand{\lsim}{\lesssim}
\newcommand{\Msun}{\text{M}_\odot}
\newcommand{\Lsun}{\text{L}_\odot}
\newcommand{\Rsun}{\text{R}_\odot}
\newcommand{\Zsun}{Z_\odot}
\newcommand{\au}{\text{AU}}

\newcommand{\gigayr}{\text{Gyr}}
\newcommand{\megayr}{\text{Myr}}
\newcommand{\erg}{\text{erg}}
\newcommand{\kelvin}{\text{K}}

\newcommand{\meter}{\text{m}}
\newcommand{\km}{\text{km}}
\newcommand{\um}{{\rm\mu m}}

\begin{document}
\title{The impact of stellar metallicity on the habitable zone}

\author{S. Ciabattini\inst{1,2}\corrauth{stefano.ciabattini@unifi.it}\and L. Pino\inst{2}\email{lorenzo.pino@inaf.it}\and S. Salvadori\inst{1,2}\email{stefania.salvadori@unifi.it}\and L. Testi\inst{2,3}\email{leonardo.testi@unibo.it}}

\institute{Dipartimento di Fisica e Astrofisica, Università degli Studi di Firenze, Via G. Sansone 1, 50019 Sesto Fiorentino, Italy
     \and INAF – Osservatorio Astrofisico di Arcetri, Largo E. Fermi 5, 50125, Firenze, Italy
     \and Alma Mater Studiorum, Università di Bologna, Dipartimento di Fisica e Astronomia (DIFA), Via Gobetti 93/2, 40129 Bologna, Italy}

\date{Received August 4$^{\rm th}$ $2026$; accepted November 25$^{\rm th}$ $2026$}

\abstract{The Habitable Zone (HZ) of a star is the orbital region where an Earth-like planet can sustain liquid water on its surface. The HZ location and extent mostly depend on the luminosity and effective temperature of the host star, which also depend on stellar metallicity. Yet, the detailed effects of stellar metallicity on the HZ remain poorly explored. In this work, we assess the effects of stellar metallicity on the inner and outer boundaries of the HZ of F, G, K, and M stars. To this aim, we assume a planet with the mass and size of the Earth and a $\text{CO}_2$-$\text{H}_2\text{O}$-$\text{N}_2$ atmosphere. First, we asses the impact on the HZ due to changes in the bolometric luminosity and effective temperature of low-mass Main Sequence stars for metallicities $-2.2\leq{\rm[Fe/H]}\leq+0.5$. We then use a custom forward climate model based on the open-source code \texttt{HELIOS} to explore the potential impact on the HZ of different atmospheric heating and cooling rates arising from detailed changes in stellar spectra. We show that the effect of stellar metallicity on the HZ is mostly determined by changes in bolometric luminosity and effective temperature, while different spectral features produce a change in the planetary atmosphere response that shifts the HZ location by an order of magnitude less. Across the explored metallicity range, the HZ orbital distance increases with stellar mass, while for a given stellar mass a higher (lower) metallicity yields a HZ closer to (farther from) the host star. Overall, during stellar evolution the HZ moves outward due to increasing luminosity and effective temperature. At lower metallicity, the HZ evolves faster and results wider. In addition, at lower metallicity the minimum stellar mass for which the HZ remains beyond the tidal locking radius is lower.}

\maketitle
\nolinenumbers
\section{Introduction}
Since the discovery of the first extrasolar planet around 51 Pegasi \citep{Mayor+95}, the number of confirmed planetary system has surpassed 4820, for a total of more than 6300\footnote{\href{https://exoplanetarchive.ipac.caltech.edu}{NASA exoplanet archive.}} exoplanets discovered so far \citep{Christiansen+25}.
One of the main goals of ongoing and future surveys for exoplanets detection is to find planets in the habitable zone (HZ) of their host star, defined as the orbital region where a terrestrial planet with a CO$_{2}$–H$_{2}$O–N$_{2}$ atmosphere can maintain liquid water on its surface \citep{Huang59,Hart79,Kasting+93,Selsis+07,Abe+11,PierrehumbertGaidos11,Kopparapu+13a,Cullum+14,RamirezKaltenegger14,RamirezKaltenegger16}. 
Typically, the inner (IHZ) and the outer (OHZ) edge of the HZ are estimated using a climate model for the planet's atmosphere under the irradiation from the host star \citep[e.g., see][]{Kasting+93,Kopparapu+13a,RamirezKaltenegger14,RamirezKaltenegger16,Turbet+23}.

The most conservative estimate for the IHZ corresponds to the orbital distance where the planetary atmosphere enters the moist greenhouse (or "water-loss") limit. This is the climate tipping point where the lower part of the atmosphere above the surface - the troposphere - warms to such an extent that the cold trap in the upper atmosphere becomes ineffective. Then, water vapor reaches the stratosphere and undergoes photodissociation, with the consequent loss of hydrogen to space that depletes an essential element for $\text{H}_2\text{O}$ reformation \citep{Kasting88,Kasting+93,RamirezKaltenegger14}.
As a consequence, the oceans slowly dry out and the planet evolves towards planetary desiccation. 
Less conservative IHZ estimates are given by the runaway greenhouse limit, and the "recent Venus" limit \citep{Kasting+93,Kopparapu+13a}. The former is the point in which the atmosphere experiences an uncontrolled increase in temperature, due to the absorption of the planet's thermal emission and driven by the strong infrared water opacity, until the oceans boil \citep[e.g.][]{Komabayashi67,Ingersoll69,Kasting88,Boukrouche+21}. The latter is based on the inferred absence of water on Venus for the last billion of years \citep{SolomonHead91}.

On the other side, the OHZ is typically defined by the "maximum greenhouse limit", the point where a weaker greenhouse effect due to $\text{CO}_2$ condensation, combined with an increasing planetary albedo due to $\text{CO}_2$ Rayleigh scattering, lowers the surface temperature below $273~\kelvin$, ultimately causing water to freeze \citep{Kasting91,Kopparapu+13a}. A less conservative choice for the OHZ is the "early Mars" limit, which is based on the inference that Mars had liquid water on its surface $\approx3.8~\gigayr$ ago \citep{Bibring+06}

Although the location of the HZ boundaries might vary due to several factors, such as the planet's mass \citep{Kopparapu+14}, tidal locking \citep{DriscollBarnes15,Barnes17}, atmospheric composition \citep{Goldblatt+13,RamirezKaltenegger14,Chaverot+23}, tectonic and volcanic activity \citep{RamirezKaltenegger17,MeadowsBarnes18}, and the environmental level of high-energy radiation the planet is subjected to \citep{Spinelli+23,Spinelli+24}, it is primarily determined by the host star's properties, such as the luminosity and the effective temperature \citep{Kasting+93,Kopparapu+13a}. 
The impact of stellar metallicity on the HZ has been partially explored in the literature, although for very limited ranges in stellar mass and metallicity \citep[][]{Young+12,DanchiLopez13}. Moreover, the HZ estimation is based on prescriptions obtained assuming solar metallicity, i.e. not accounting for the putative effects on the HZ from the different spectral features driven by metallicity \citep[][]{Valle+14,Gallet+17}.
The abundance of metals in a star determines its opacity, which in turn governs the stellar luminosity, effective temperature and detailed spectrum. 
In general, the lower the metallicity of a star, the less opaque its interior is to radiation, which consequently reaches the stellar surface more efficiently. Hence, the star is brighter, slightly bigger, and hotter, as it run hydrogen burning more rapidly \citep[e.g.][]{Kippenhahn+13}.
Finally, the metallicity of a star also affects its spectrum, as it is a direct readout of the star's atmospheric composition, temperature, and density \citep[e.g.][]{Hubeny15}.
Indeed, for a given stellar mass, the lower the metallicity, the higher the effective temperature, and the harder the spectrum, i.e. it peaks at shorter wavelengths. In addition, strong metal absorption lines (e.g., iron, magnesium, calcium) weaken or disappear in the low-metallicity regime \citep[e.g.][]{Husser+13}.

Ultimately, the impact of stellar metallicity is expected to be twofold. 
First, the amount of incident radiation on a planet at a specific orbital distance (insolation) is intrinsically different, due to the metallicity-dependent stellar luminosity.
Second, the effect of metallicity on the color (i.e. effective temperature) and on the spectral emission of the host star, affects the balance between heating and cooling in the planetary atmosphere. Indeed, this is determined by the amount of incoming shortwave radiation (especially in the visible band) which is absorbed by the atmosphere, and the amount of thermal emission (in the infrared band) of the planet. 
A different spectral distribution of the stellar irradiation could change such balance within the planetary atmosphere, determining a shift in effective location of one specific HZ edge.

In this paper, we investigate the impact of stellar metallicity on the habitable zone of a star for a wide range of both stellar mass and metallicity. 
To this aim, we exploit evolutionary tracks of low mass stars with absolute metallicity, $Z_\star$, from $0.0001$ to $0.06$ \citep{Chen+14} to retrieve the stellar physical properties at specific ages. 
Then we use the model of \citet{Kopparapu+13a} to compute the location of the HZ, adopting the moist greenhouse limit for the IHZ and the maximum greenhouse limit for the OHZ. 
Moreover, we develop a new forward climate modeling technique to investigate the effect of stellar metallicity on the balance between heating and cooling in the atmosphere of a planet located at the IHZ.
To do this, we assume an Earth-mass and Earth-radius planet equipped with a $\text{CO}_2$-$\text{H}_2\text{O}$-$\text{N}_2$ atmosphere, and use a climate model to determine the balance conditions at the moist greenhouse limit.
We further discuss how the stellar evolution affects the location of the HZ for different stellar metallicity, and what is the impact of this on the 4 Gyr continuous habitable zone, also in relation to the tidal locking radius.

The paper is organized as follows: in Sect.~\ref{sec:method} we describe our analysis of stellar evolutionary tracks and the main sequence phase identification criterion, and summarize the HZ model from \citet{Kopparapu+13a}. Then, we introduce the climate model and our procedure to evaluate the putative effect of metallicity on the planetary effective flux at the IHZ. We present our main results in Sect.~\ref{sec:results}, and those from the climate model in Sect.~\ref{sec:seff_effect} where we also compare the two. In Sect.~\ref{sec:discussion} we discuss our results comparing with other works in the literature, and draw our conclusions in Sect.~\ref{sec:conclusions}. 

\section{Model description}\label{sec:method}
In our model we use stellar evolutionary tracks to compute the luminosity and effective temperature for a grid of stellar models with mass $M_\star$ and absolute metallicity $Z_\star$, at specific stellar ages ($1$, $5$, and $10~\gigayr$).
For each host star model, we calculate the extension of the HZ using the formulation of \citet{Kasting+93} and the results from \citet{Kopparapu+13a,Kopparapu+13b}, in the assumption that the major effect of stellar metallicity on the HZ is due to the host star's luminosity and effective temperature.
Moreover, in order to test this assumption we use a one dimensional (1-D) climate model for the planet's atmosphere and compute the location of the IHZ accounting for both the different stellar color and the planetary response under the irradiation from a host star with non-solar metallicity.
To this aim, we employ the open-source 1-D radiative-convective and GPU-based code \texttt{HELIOS} \citep{Malik+17}, which has been specifically designed to self-consistently calculate the temperature-pressure profile of a planet's atmosphere in radiative-convective equilibrium, in the two-stream approximation \citep{Heng+14,Malik+19a,Malik+19b,Whittaker+22}. 
We model the irradiation of the host star with a synthetic spectrum, defined by the stellar parameters predicted by evolutionary tracks at a given age, and generated by interpolating on grids of spectra from the PHOENIX library \citep{Husser+13}. 

In the following subsections we explain our model in more detail, including the analysis of evolutionary tracks (Sect.~\ref{sec:tracks_solarZ}), the main sequence phase identification (Sect.~\ref{sec:MSidentification}), the HZ formulation (Sect.~\ref{sec:HZ}), the spectra generation routine (Sect.~\ref{sec:PHOENIX}), the climate model and our procedure to estimate the IHZ location (Sect.~\ref{sec:model_helios}).

\subsection{Stellar tracks and reference solar metallicity}
\label{sec:tracks_solarZ}
\begin{table}
\caption{\label{tab:solar_data}Measured physical properties of the Sun used in this work.}
    \begin{tabular}{lccc}
        \hline \hline
        Solar data&Symbol&Value&Ref.\\
        \hline
        Irradiance & $S_0$ & $1.36\x10^{6}\erg~\text{s}^{-1}~\text{cm}^{-2}$ & (1)\\
        Age & $A_{\odot}$ & $4.567~\gigayr$ & (2)\\
        Luminosity\tablefootmark{a} & $L_{\odot}$ & $3.85\x10^{33}\erg~\text{s}^{-1}$ & ...  \\
        Radius & $R_{\odot}$ & $6.96\x10^{10}$ cm & (3)\\
        Temperature & $T_{\mathrm{eff}\odot}$ & $5772~\kelvin$ & (3)\\
        \hline
    \end{tabular}
    \tablebib{(1)~\cite{Kopp+11};
    (2) \citet{Connelly+12}; (3) \citet{Prsa+16}.
    }
    \tablefoot{
    \tablefoottext{a}{The solar luminosity is calculated from $S_0$ at $1~\au$.}
    }
\end{table}
\begin{figure}
    \centering
    \includegraphics[width=\hsize]{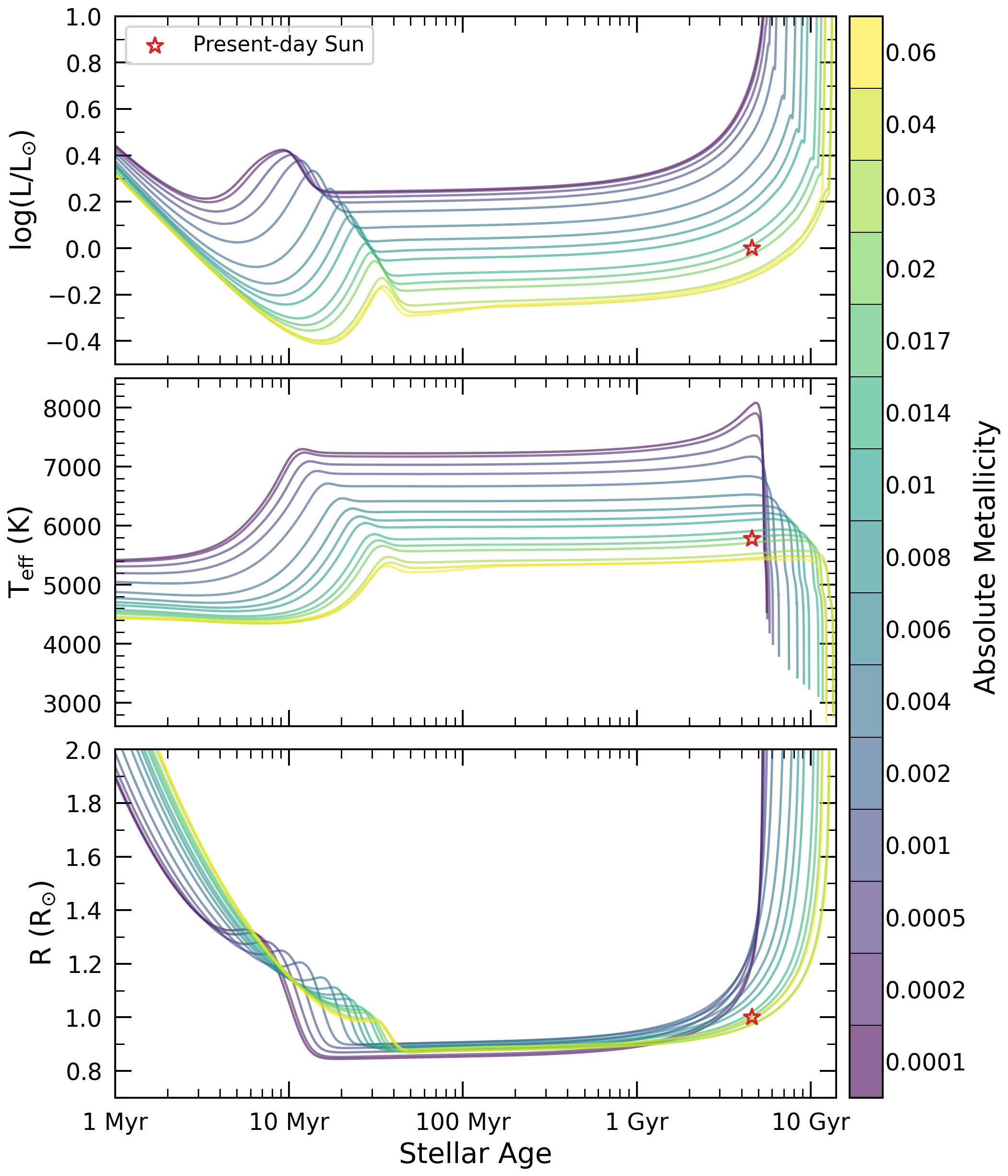}
    \caption{Luminosity (top), effective temperature (middle), and radius (bottom) of stars with $M=1~\Msun$ from PARSEC evolutionary tracks, as a function of the stellar age and color-coded for (absolute) metallicity \citep{Bressan+12,Chen+14}. In each panel, the red star is the solar value (see also \Cref{tab:solar_data}).}
    \label{fig:solarZ_calibration}
\end{figure}
In this study we exploit stellar evolutionary tracks for low-mass stars in the range $0.1~\Msun\leq{M_\star}\leq2~\Msun$, with a mass resolution of $0.02~\Msun$ between $0.1~\Msun$ and $0.2~\Msun$ and $0.05~\Msun$ elsewhere. 
We consider models for absolute metallicity of $Z_\star=0.0001$, $0.0005$, $0.001$, $0.002$, $0.004$, $0.006$, $0.008$, $0.01$, $0.014$, $0.017$, $0.02$, $0.03$, $0.04$, and $0.06$ \citep{Chen+14}.
These tracks are computed with the PARSEC code \citep{Bressan+93,Bressan+12}, which  provides stellar properties as a function of the stellar age: the total luminosity, $L_\star$ (in units of $\Lsun$), the effective temperature, $T_{\mathrm{eff}}$, the radius, $R_\star$ (in cm, converted here in units of $\Rsun$), the central hydrogen composition in mass fraction, $H_{\rm central}$, and the fraction of the total luminosity produced during H-burning.
All the tracks start from the pre-Main Sequence (pre-MS) phase, the duration of which could vary between a few Myrs for $M=2~\Msun$ up to a few hundreds of Gyr for $M=0.1~\Msun$, also depending on metallicity \citep[see Fig. 9 from][]{Bressan+12}.
Then, stellar tracks enter the Main Sequence (MS) phase and their evolution is followed for a different temporal range, depending on the initial stellar mass.
Very low-mass stars with $M_\star\leq0.45~\Msun$ never leave the MS phase, while stars with $M_\star>0.45~\Msun$ reach the red giant branch (RGB) phase and their evolution is followed up to the asymptotic giant branch (AGB) phase. 

The latest measurements of the Sun's chemical composition yields a solar metallicity of $\Zsun=0.014$ \citep{Asplund+09,Asplund+21}. However, the PARSEC code was calibrated assuming a metallicity of $\Zsun=0.015$, along with the solar abundance of hydrogen, $X_\odot=0.74$, and helium, $Y_\odot=0.25$, from \citet{Caffau11a}.
Low-mass stars evolutionary tracks used in this work are computed with the PARSEC code, but are provided for specific sets of $X$, $Y$, and $Z$, without including a grid for the solar composition \citep{Chen+14}.
Consequently, for the purposes of this study, we first need to identify the value of $Z$, among the available options, that is most representative of the solar metallicity. 
To this end, we analyze the $M_\star=1~\Msun$ evolutionary tracks across the grid of available metallicities to identify the model that best reproduces the observed properties of the present-day Sun (listed in \Cref{tab:solar_data}). Then, we adopt the corresponding value of $Z$ as our reference solar metallicity.
In \Cref{fig:solarZ_calibration} we show the evolution, between an age of $1~\megayr$ and $14~\gigayr$, of the stellar luminosity (top panel), the effective temperature (middle panel), and the radius (bottom panel), for $M_\star=1~\Msun$ stellar tracks with different metallicity. 
Overall, the $Z_\star=0.017$ track appears as the closest to the present-day solar properties. Thus, here we assume $Z_\star=0.017$ as a reference value for the solar metallicity. 

\subsection{Main sequence phase identification}
\label{sec:MSidentification}
\begin{figure}
    \centering
    \includegraphics[width=\hsize]{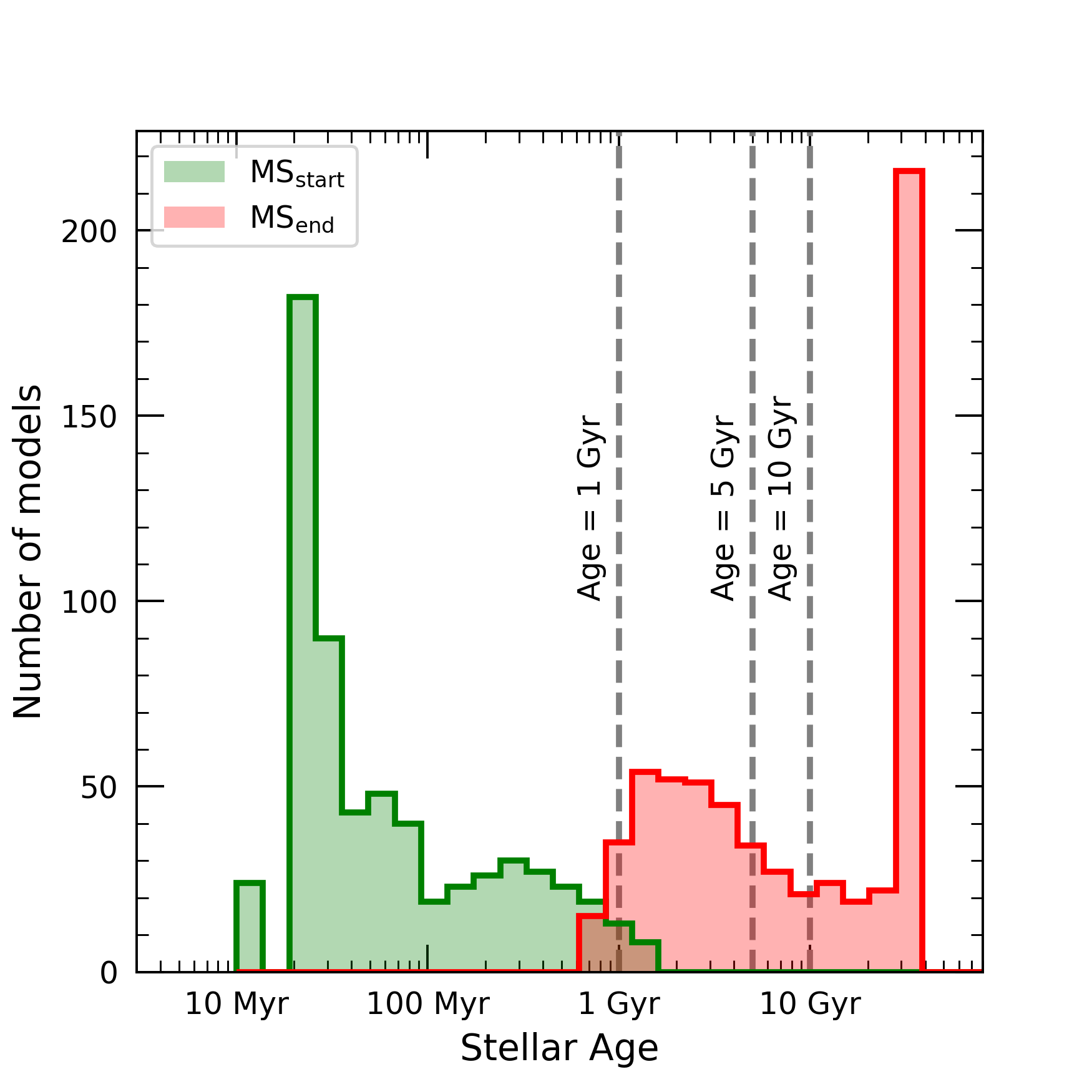}
    \caption{Stellar age distribution of the start (green histogram) and the end (red histogram) of the MS phase for all models considered in this work. Vertical lines represent the three ages at which we performed our calculations.}
    \label{fig:MSdistribution}
\end{figure}
The stellar tracks used in this work span multiple evolutionary phases, whereas our interest is restricted to the HZ of MS stars.
Hence, for each stellar model we identify the MS phase as the temporal interval between the age when the stellar luminosity is entirely powered by hydrogen burning rather than gravitational contraction, ${\rm MS_{start}}$, and the age at which the hydrogen reservoir in the core is exhausted, ${\rm MS_{end}}$.
One might argue that the MS would actually start earlier, i.e. when $L_{\rm H}\neq0$ for the first time, even if the star is still undergoing gravitational contraction. 
However, the end of the pre-MS phase is generally difficult to identify unambiguously, since stellar interiors experience rapid structural readjustments that may temporarily switch hydrogen burning on and off over very short timescales \citep[e.g.][]{StahlerPalla04,Kippenhahn+13}. 

In \Cref{fig:MSdistribution} we show the distribution of ${\rm MS_{start}}$ (green histogram) and ${\rm MS_{end}}$ (red histogram) as a function of the stellar age for all models with $0.1~\Msun\leq{M_\star}\leq2~\Msun$ and $0.0001\leq Z\leq0.06$. 
The green histogram shows that, at a stellar age of $1~\gigayr$ a small fraction of models has not yet reached the MS, whereas all models are in the MS at $5~\gigayr$ and $10~\gigayr$. 
Conversely, the red histogram indicates that the fraction of models that have already left the MS increases with stellar age.
Accordingly, in the following analysis we considered only models  that at the specific age, $A$, have ${\rm MS_{start}}\leq{A}\leq{\rm MS_{end}}$, i.e. that are within the MS phase.

\subsection{The habitable zone}
\label{sec:HZ}
In this work, we follow \citet{Kopparapu+13a} by assuming an Earth-mass and Earth-radius orbiting planet with a $\text{CO}_2-\text{H}_2\text{O}-\text{N}_2$ atmosphere. 
We implicitly assume that the composition of the planetary atmosphere remains constant, regardless of the metallicity of the host star. To a first approximation, the composition of rocky exoplanets reflects that of the composition of solid material (dust, planetesimals, pebbles) in the protoplanetary disk \citep[e.g.,][]{Adibekyan+21}. Variations in the metallicity of the host star can be traced back to variations in the metallicity of the molecular cloud from which the star formed. Tracing these variations through to the composition of dust, pebbles, and planetesimals is a complex task and lies beyond the scope of this paper. 

We compute the orbital distance of the HZ using \citep{Kasting+93}
\begin{equation}
    d_\text{HZ}=\left(\dfrac{L_\star/\Lsun}{S_{\mathrm{eff}}}\right)^{1/2},
    \label{eq:kp+13a}
\end{equation}
where $L_\star$ is the host star luminosity in units of $\Lsun$, and $S_\mathrm{eff}$ is the effective flux at the planet's top of the atmosphere (TOA) in units of the solar constant $S_0$ (see \Cref{tab:solar_data}). 
For $S_\mathrm{eff}$, we use the result of the 1-D radiative-convective cloud-free climate model from \citet{Kopparapu+13a}, which provides the parametric equation valid for effective temperatures $2600~\kelvin\leq{T_\mathrm{eff}}\leq7200~\kelvin$
\begin{equation}
S_{\mathrm{eff}}=S_\odot+aT_\star+bT_\star^2+cT_\star^3+dT_\star^4,
    \label{eq:kp+13b}
\end{equation}
where $T_\star=\left(T_{\mathrm{eff}}-5780~\kelvin\right)$. 
For the inner and outer edge of the HZ, we adopt the moist greenhouse limit and the maximum greenhouse limit, respectively, and use the values of $S_\odot$, $a$, $b$, $c$, and $d$ as provided by \citet{Kopparapu+13b} in Table 3. 

\begin{figure}
    \centering
    \includegraphics[width=\hsize]{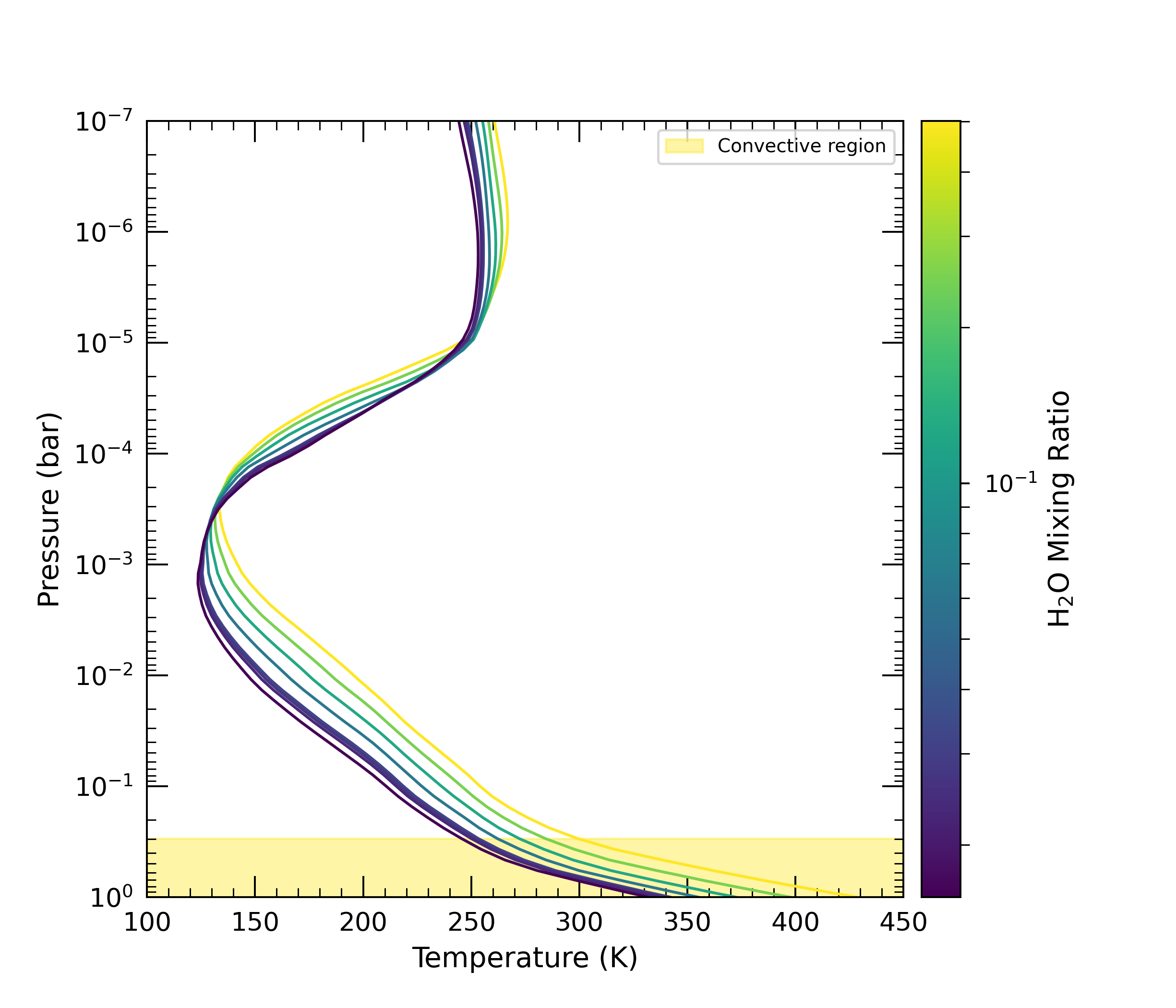}
    \caption{Temperature-pressure profiles at the radiative-convective equilibrium for the atmosphere of an Earth-like planet located at the IHZ of a 1 Gyr old Sun. Curves are color-coded according to the $\text{H}_2\text{O}$ volume mixing ratio. The shaded area is the convective part of the atmosphere in the case of the yellow profile.}
    \label{fig:tp}
\end{figure}

\subsection{Climate model and \texttt{HELIOS} setup}\label{sec:model_helios}
In this subsection we describe our climate model, and the setup of the numerical code \texttt{HELIOS} that we use for the planetary atmosphere. In particular, we present our new procedure, specifically developed to estimate the location of the IHZ around stars with non-solar metallicity. 
Our goal is to study whether the host star's metallicity could alter the relationship between $S_\mathrm{eff}$ and $T_\mathrm{eff}$ at the IHZ, due to the response of the planet's atmosphere to a different spectral emission.

The standard way to model the IHZ at the moist greenhouse limit is through inverse climate modeling \citep[e.g.][]{Kasting+93,Kopparapu+13a}. 
In this approach, the temperature–pressure (T–P) profile of the atmosphere is assumed to follow a moist pseudoadiabat in the troposphere (Kasting 1988) and an isothermal profile in the stratosphere. The radiative transfer is then solved through the atmosphere for different surface temperatures to determine the effective TOA flux of the planet corresponding to the moist greenhouse limit. 
Instead, in this work we adopt a forward climate modeling approach, and developed a new procedure to compute the location of the IHZ. To our knowledge, this is the first time that this kind of approach is used for HZ calculations. In particular, in our model we derive the structure of the planetary atmosphere at the radiative-convective equilibrium for a given incident TOA flux, providing the volume mixing ratios (VMRs) of atmospheric chemical species as an input. 

Regarding the planet and the chemical composition of its atmosphere, here we follow \citet{Kopparapu+13a} and assume a planet with the mass and the radius of the Earth, equipped with a cloud-free $\text{CO}_2$-$\text{H}_2\text{O}$-$\text{N}_2$ atmosphere. 
For consistency, at the bottom of the atmosphere we adopt $1~\text{bar}$ of $\text{N}_2$ (which is not contributing to the greenhouse effect), and $5.2\x10^{-4}~\text{bar}$ of $\text{CO}_2$ \citep[corresponding to $330$ ppm, see][]{Kopparapu+13a}. The partial pressure of $\text{H}_2\text{O}$ is determined by its VMR, which in our model is a free parameter varied to find the moist greenhouse limit.
The vertical structure of the atmosphere is derived in the two-stream approximation, in which the atmosphere is divided into multiple layers ($\sim100$), and for each layer the upward and downward fluxes are iteratively computed until the radiative-convective equilibrium is reached \citep[e.g.][]{Malik+19b}. 
To this end, we use the code \texttt{HELIOS} \citep{Malik+17,Malik+19a,Whittaker+22} including opacities \citep{Barber+06,Rothman+10} and Rayleigh scattering \citep{Cox00,Wagner&Kretzschmar08}. In particular, opacities are taken from the DACE\footnote{https://dace.unige.ch/opacityDatabase} database, which includes \texttt{HELIOS}-compatible \citep[i.e. generated with \texttt{HELIOS-K}, ][]{Grimm+15,Grimm+21} opacity tables for a wide variety of atoms and molecules. 
Opacity tables are interpolated on wavelength over a grid spanning between $0.25~\um$ and $500~\um$, with a spectral resolution of $50$. For the temperature iteration we follow \citet{Malik+19a} and assume a k-correlation with $20$ gaussian point in each bin of wavelength. 
For the planetary internal temperature we assume $T_{\text{int}}=35~\kelvin$, which corresponds to the average heat flux measured on Earth \citep{Davies&Davies10}, while for the planetary albedo we use the Earth mean value of $0.3$ \citep{Goode+01}. 
In our forward climate modeling approach we self-consistently compute the T-P profile at radiative-convective equilibrium. 
Hence, in order to mimic the convective nature of a moist troposphere we use an adiabatic coefficient, $\kappa_{\text{moist}}$, equivalent to the average moist adiabatic lapse rate measured on Earth, $\Gamma_s=6.5~\kelvin~\km^{-1}$ \citep{Daidzic19}. From the definition of the adiabatic coefficient, and using the hydrostatic equilibrium, the perfect gas law, and the definition of lapse rate, $dT/dz=-\Gamma_s$, we have
\begin{equation}
    \kappa_{\text{moist}}\equiv\left(\dfrac{d\ln T}{d\ln P}\right)_S=\left(\dfrac{P}{T}\right)\dfrac{dT}{dP}=\dfrac{R_g}{{\mu}g}\Gamma_s,
    \label{eq:kmoist}
\end{equation}
where $P$ is the pressure, $T$ the temperature, $S$ the entropy, $R_g$ the gas constant, $g$ the Earth's gravity, $z$ is the altitude in the atmosphere, and $\mu=18.02$ the mean molecular weight of water vapor \citep{Marshall&Plumb08}. We find $\kappa_{\text{moist}}\simeq0.31$. 
\begin{figure}
    \centering
    \includegraphics[width=\hsize]{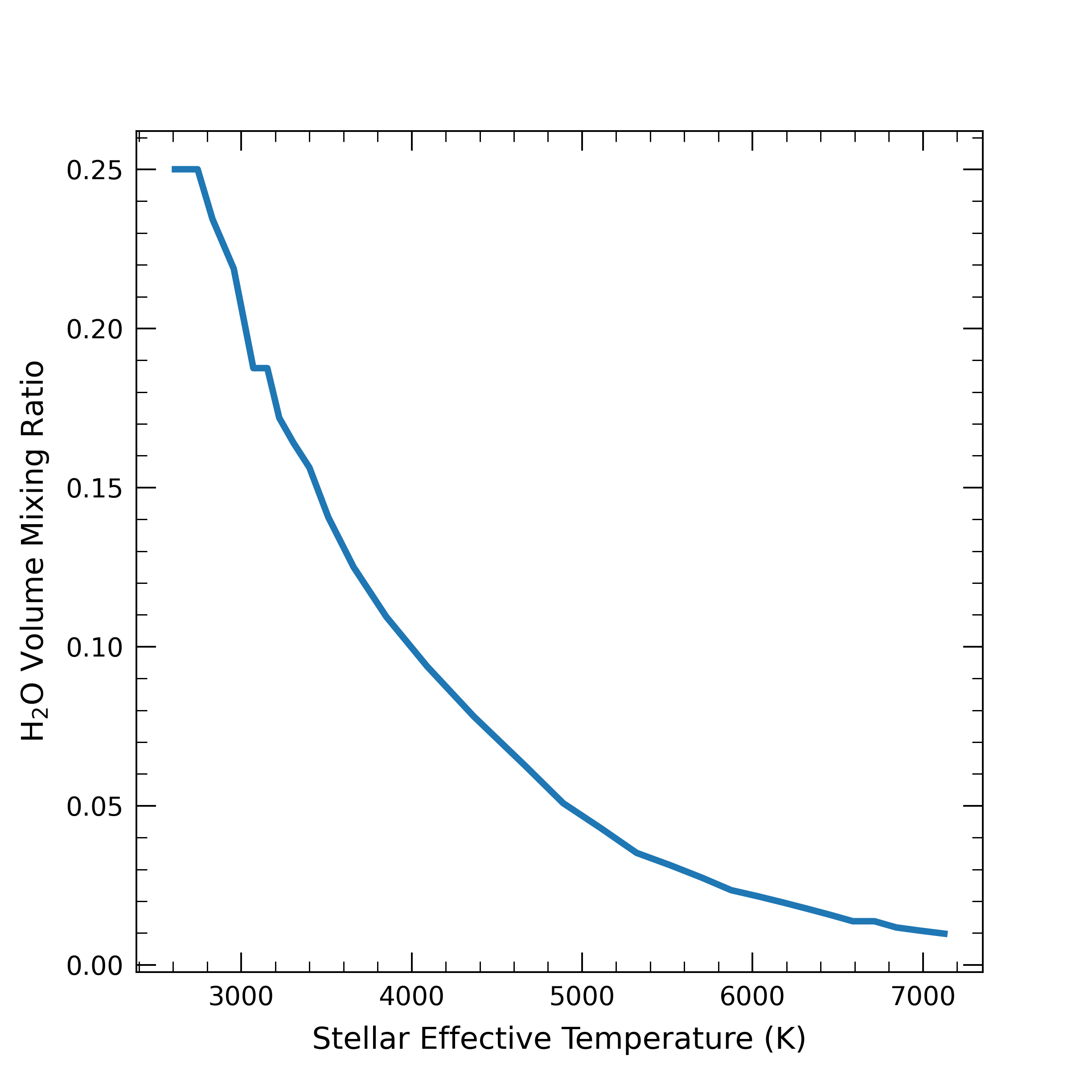}
    \caption{Relation between the effective temperature of the host star with solar metallicity, at an age of $1\gigayr$, and the $\text{H}_2\text{O}$ volume mixing ratio in the planet's atmosphere at the moist greenhouse limit, resulting from our calculations at solar metallicity.}
    \label{fig:VMReq_vs_Teff}
\end{figure}
In \Cref{fig:tp} we show the T-P profiles obtained with this setup, for a planet located at the IHZ around a 1-Gyr old star with $M=1~\Msun$ and ${\rm[Fe/H]}=0$. Each profile is computed at the radiative-convective equilibrium, and is color coded according to the $\text{H}_2\text{O}$ VMRs (see the colormap). The yellow shaded area identifies the convective region of the atmosphere in the case of the yellow profile, extending from the convective boundary (at $P\simeq0.3~\text{bar}$) down to the surface ($P=1~\text{bar}$).
Overall, we see that the profiles share a similar shape. Moving from the top (low $P$) to the bottom (high $P$) of the atmosphere, they are (almost) isothermal in the uppermost layers, then the temperature decreases for increasing pressure until a temperature inversion occurs at the tropopause ($P\approx10^{-4}-10^{-3}$ bar). In the underlying layers, the temperature increases toward the surface. In particular, the temperature gradient increases at the location of the convective boundary, as the mode of energy transport shifts from radiative to convective\footnote{The pressure (i.e., altitude) where this occurs depends on the $\text{H}_2\text{O}$ VMR.}. Finally, from \Cref{fig:tp} we see that for higher $\text{H}_2\text{O}$ VMRs, the temperature at the surface is higher. 

\subsubsection{Synthetic stellar spectra}
\label{sec:PHOENIX}
In \texttt{HELIOS} the host star is represented by a stellar spectrum, which is provided as an input to the code. Hence, for each host star with mass $M_\star$ and metallicity $Z_\star$ in our model we produce a synthetic spectrum using the \texttt{star-tool} module included in the \texttt{HELIOS} distribution \citep{Malik+17}.
To this aim, we extract the effective temperature, $T_{\mathrm{eff}}$, and the radius, $R_\star$, from PARSEC evolutionary tracks at a specific age, and associate a synthetic spectrum to it.
Then, we compute the surface gravity as $\log{g}=\log\left(GM_\star\right)-2\log{R_\star}$ together with the metallicity indicator ${\rm[Fe/H]}=\log\left(Z_\star/Z_\odot\right)$, where $Z_\odot=0.017$ as discussed in Section \ref{sec:tracks_solarZ}. 
All spectra have been generated by interpolating within the PHOENIX library \citep{Husser+13}, which provides grids of spectra for $2300~\kelvin\leq{T_\mathrm{eff}}\leq8000~\kelvin$, $0\leq\log{g}\leq+6.0$, $-4.0\leq{\rm[Fe/H]}\leq+1.0$ and $\alpha$-enhancement values in $-0.2\leq[\alpha/Z_\star]\leq+1.2$. 
Here we assume ${[\alpha/Z_\star]}=0$, corresponding to chemical abundances that scale linearly with metallicity. The effect of non-solar abundance patterns on the habitable zone will be explored in future work.
Note that for the interpolation of spectra we adopt  the same wavelength grid of the opacity tables used for the planetary atmosphere (see Section \ref{sec:model_helios}). 
\begin{figure}
    \centering
    \includegraphics[width=\hsize]{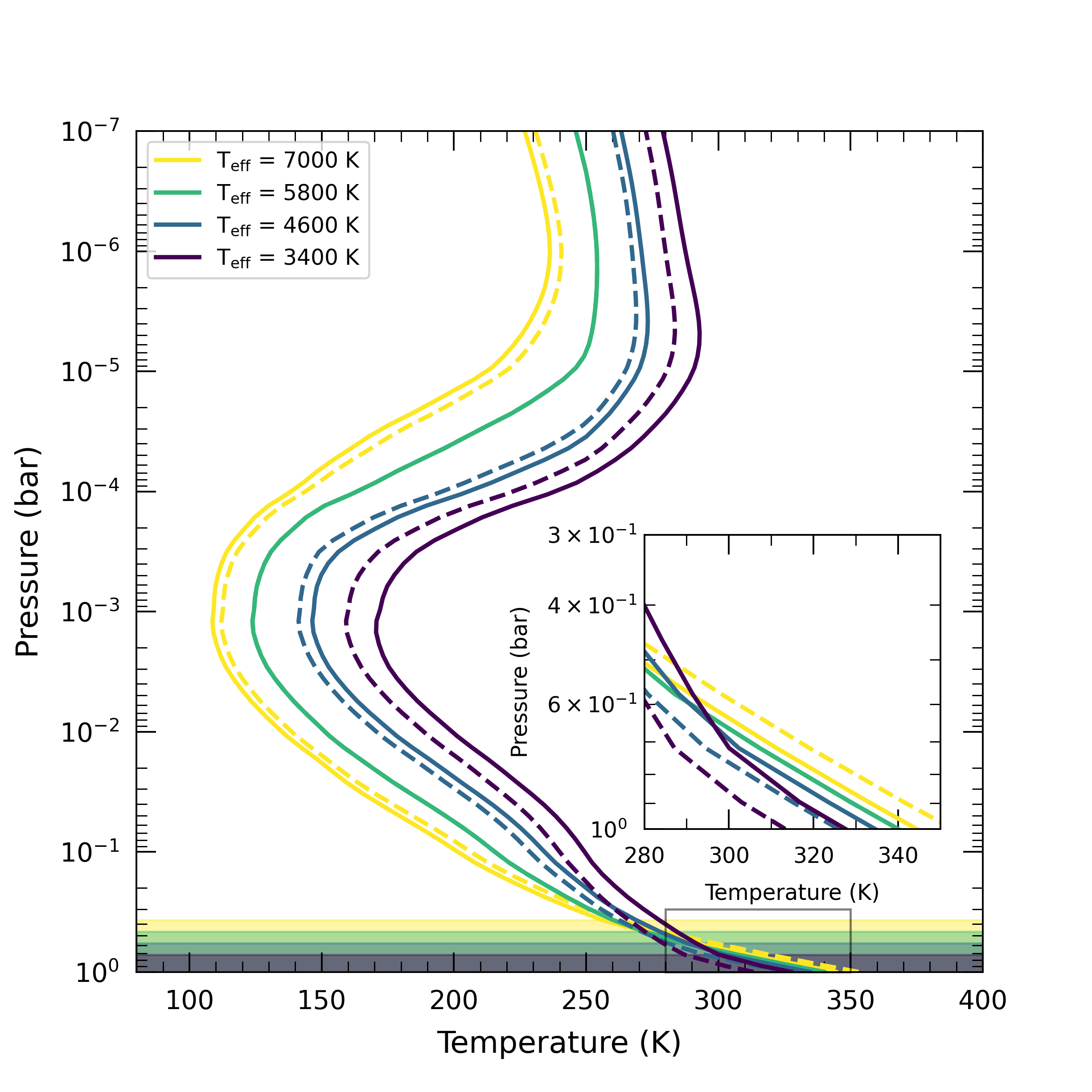}
    \caption{As in \Cref{fig:tp} but here the colors identify host stars with different $T_\mathrm{eff}$, while the $\rm{H}_2\rm{O}$ VMR is the same for all cases, $\rm{VMR}=0.026$. Solid profiles are obtained assuming the same incident flux $S_\mathrm{TOA}=S_\mathrm{eff}(5800~\kelvin)$, while dashed profiles have $S_\mathrm{TOA}=S_\mathrm{eff}(T_\mathrm{eff})$ through \Cref{eq:kp+13b}. Shaded areas are relative to solid profiles, and identify the convective region of the atmosphere, extending from the convective boundary ($P\simeq{0.4-0.7}~\text{bar}$) down to the surface ($P=1~\text{bar}$).}
    \label{fig:tp_teff}
\end{figure}
\subsubsection{Computing the IHZ of non-solar metallicity stars}\label{sec:procedure}
We now describe our two-step procedure specifically designed to estimate the orbital distance of the IHZ of stars with non-solar metallicity. 
\begin{figure}
    \centering
    \includegraphics[width=\hsize]{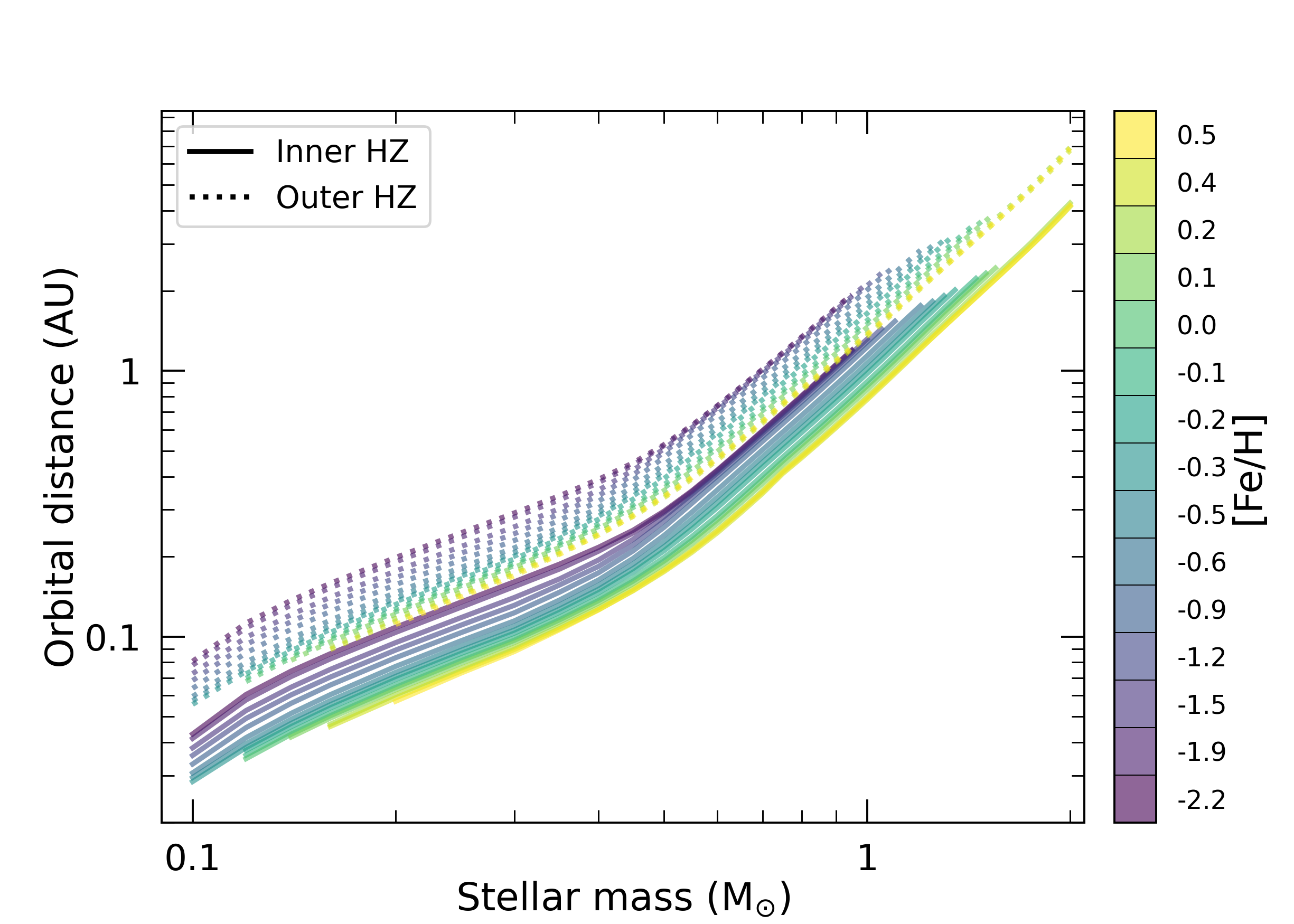}
    \caption{Orbital distance of the inner (solid) and outer (dotted) edge of the HZ around 1 Gyr old MS stars, as a function of the stellar mass and color coded for the stellar [Fe/H]. The mass range covered at a given [Fe/H] depends on the $T_{\mathrm{eff}}$ of stars (see text for details).}
    \label{fig:hz_vs_mass}
\end{figure}
First, we consider MS host star models with solar metallicity, which is expressed in terms of iron abundance, [Fe/H]. Each model is represented by a synthetic spectrum with ${\rm [Fe/H]}=0$, produced using the stellar parameters $T_\mathrm{eff}$ and $\log{g}$ as predicted by the PARSEC stellar tracks (see Sec.~\ref{sec:PHOENIX}). We compute the stellar luminosity as 
\begin{equation}
    L_{\rm spec}=4\pi{R_\star^2}\int_{\lambda_1}^{\lambda_2}F_\lambda~d\lambda,
    \label{eq:lum_integral}
\end{equation}
where $R_\star$ is the stellar radius, and $F_\lambda\equiv{F\left(\lambda\right)}$ is the flux per unit wavelength (i.e., the spectrum) at the stellar surface, defined between $\lambda_1$ and $\lambda_2$. We use $\lambda_1=0.25~\um$ and $\lambda_2=500~\um$, the same wavelength range where the opacities are defined.
For each model with ${\rm [Fe/H]}=0$, we use $L_\mathrm{spec}$ and $T_\mathrm{eff}$ in \Cref{eq:kp+13a,eq:kp+13b} to fix the planet's orbital distance at the IHZ. Then, we run \texttt{HELIOS} with the $\text{H}_2\text{O}$ VMR as a free parameter in $10^{-5}\leq{\rm VMR}\leq10^{-1}$ until the surface temperature converge{s}\footnote{We adopt a convergence criterion of $1~\kelvin$ on the surface temperature, which is sufficiently small compared to the overall thermal scale of the problem and ensures numerical stability without introducing significant differences in the inferred habitable-zone boundary.} to $T_\text{surf}=340~\kelvin$. This corresponds to the value obtained by \citet{Kopparapu+13a} at the moist greenhouse limit.
We refer to the converged $\text{H}_2\text{O}$ VMR as the \textit{equivalent}\footnote{In \citet{Kopparapu+13a}, the $\text{H}_2\text{O}$ VMR is computed self-consistently by the climate model as a function of altitude (or pressure). In contrast, within \texttt{HELIOS} the $\text{H}_2\text{O}$ VMR must be provided as an input parameter by construction, either as a constant value or as a prescribed pressure-dependent profile.} volume mixing ratio, $\mathrm{VMR_{eq}}$.
This first part of the procedure is illustrated in \Cref{fig:tp}, for a star with $M=1~\Msun$ and ${\rm[Fe/H]}=0$. As described above, these T-P profiles are calculated for the same star-planet configuration, the only difference being the atmospheric $\text{H}_2\text{O}$ VMR. We see that the effect of a higher $\text{H}_2\text{O}$ VMR is to warm up the atmosphere in the uppermost layers and below the tropopause down to the planetary surface. On the other hand, the layers immediately above the tropopause get slightly cooler. Overall, increasing the $\text{H}_2\text{O}$ VMR while fixing the stellar properties and orbital distance results in a higher surface temperature. 
By repeating this convergence routine for all ${\rm[Fe/H]}=0$ models we find that across the explored $T_\mathrm{eff}$ range, $\rm{VMR_{eq}}$ varies by more than one order of magnitude, decreasing from $0.25$ at $T_\mathrm{eff}=2600~\kelvin$ to $\approx0.01$ at $T_\mathrm{eff}=7200~\kelvin$. 
We show the relation between $\mathrm{VMR_{eq}}$ and $T_\mathrm{eff}$ in \Cref{fig:VMReq_vs_Teff}, and interpret this result in Sect.~\ref{sec:Teff_VMR_rel}.
\begin{figure}
    \centering
    \includegraphics[width=\hsize]{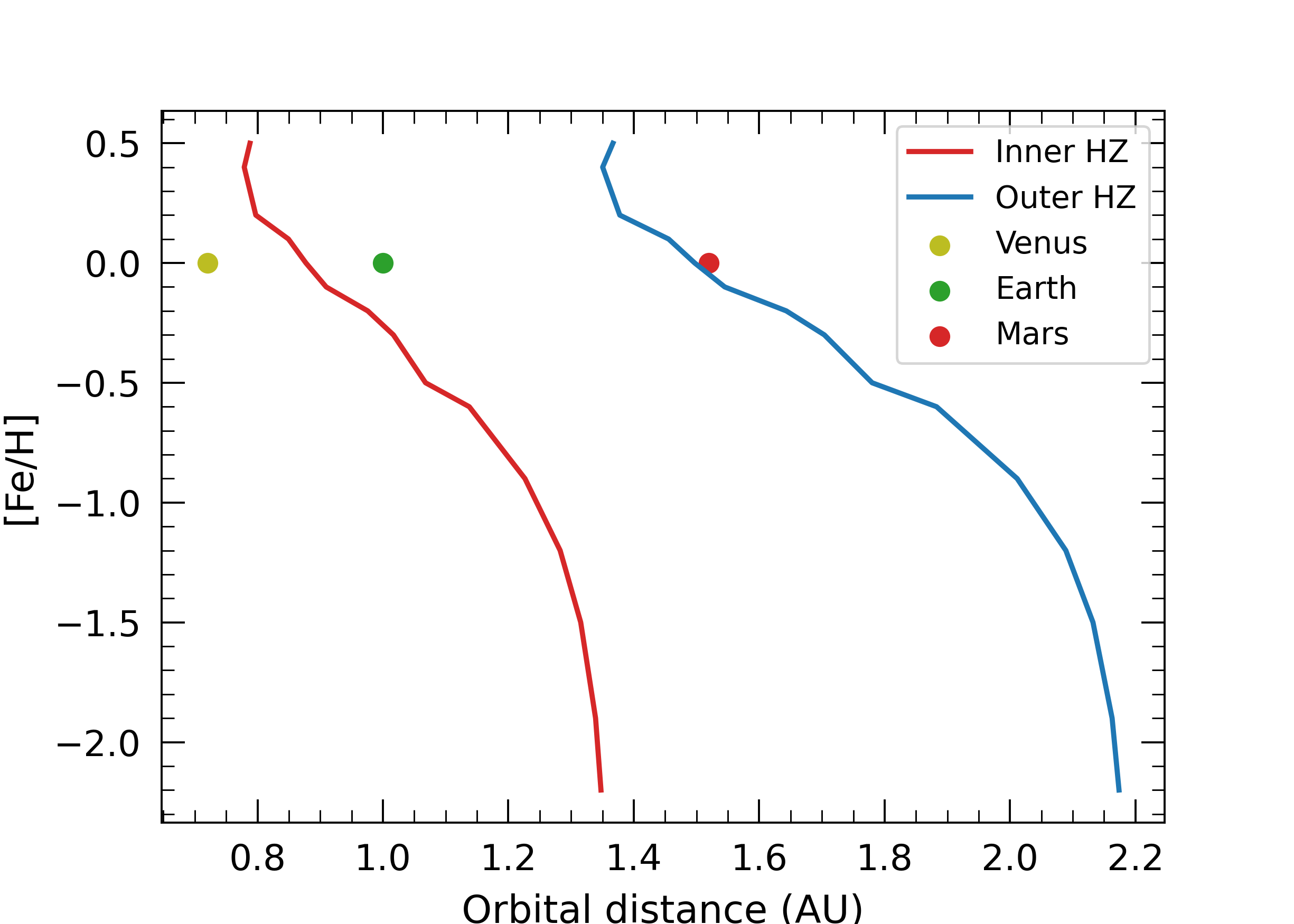}
    \caption{The inner (red) and the outer (blue) edge of the HZ of a $1~\gigayr$ old star with $1~\Msun$, as a function of the stellar [Fe/H]. Dots represent the orbital distance of Venus, Earth, and Mars around the Sun, for which ${\rm[Fe/H]}=0$.}
    \label{fig:hz_vs_feh}
\end{figure}
In the second step of our procedure, we extend the analysis to host stars with non-solar metallicity.
For each stellar model with ${\rm[Fe/H]}\neq0$, we fix the $\text{H}_2\text{O}$ VMR according to the stellar $T_\mathrm{eff}$ and using the relation found in the previous step. We then search for the new atmospheric equilibrium corresponding to the moist greenhouse limit by running \texttt{HELIOS} with the orbital distance treated as a free parameter in the range $0.001~\au\leq{d}\leq10~\au$. 
The value of $d_\text{IHZ}(M,Z)$ was determined as the orbital distance for which the surface temperature converged again to $T_\text{surf}=340~\kelvin$. 

\subsubsection{The relation between $T_\mathrm{eff}$ and $\mathrm{VMR_{eq}}$ at ${\rm[Fe/H]}=0$}\label{sec:Teff_VMR_rel}
In \Cref{fig:VMReq_vs_Teff} we show the relationship between $\mathrm{VMR_{eq}}$ and $T_\mathrm{eff}$ resulting from the first step of our procedure for host stars with solar metallicity. To clarify such relationship, one should compare the atmospheric T-P profiles of the planet at the IHZ of stars of different spectral types. However, while doing so, two factors must be taken into account. 
First, the effective flux at the planet's TOA depends on the host star's $T_\mathrm{eff}$ \citep{Kopparapu+13a}. Second, the balance between heating and cooling in the atmosphere depends on the spectral distribution of both the incident flux and the atmospheric opacity, the latter being proportional to the VMR of its chemical species. Therefore, we consider ${\rm[Fe/H]=0}$ stellar spectra with $T_\mathrm{eff}=7000~\kelvin$ for the F spectral type (yellow in \Cref{fig:tp_teff}), $T_\mathrm{eff}=5800~\kelvin$ for the G (green), $T_\mathrm{eff}=4600~\kelvin$ for the K (blue), and $T_\mathrm{eff}=3400~\kelvin$ for the M (violet). For each spectrum, we determine the $\log{g}$ from the stellar mass and radius as predicted by $Z=0.017$ PARSEC stellar tracks at an age of $1$ Gyr (see also Sect.~\ref{sec:PHOENIX}). 
\begin{figure}
    \centering
    \includegraphics[width=\hsize]{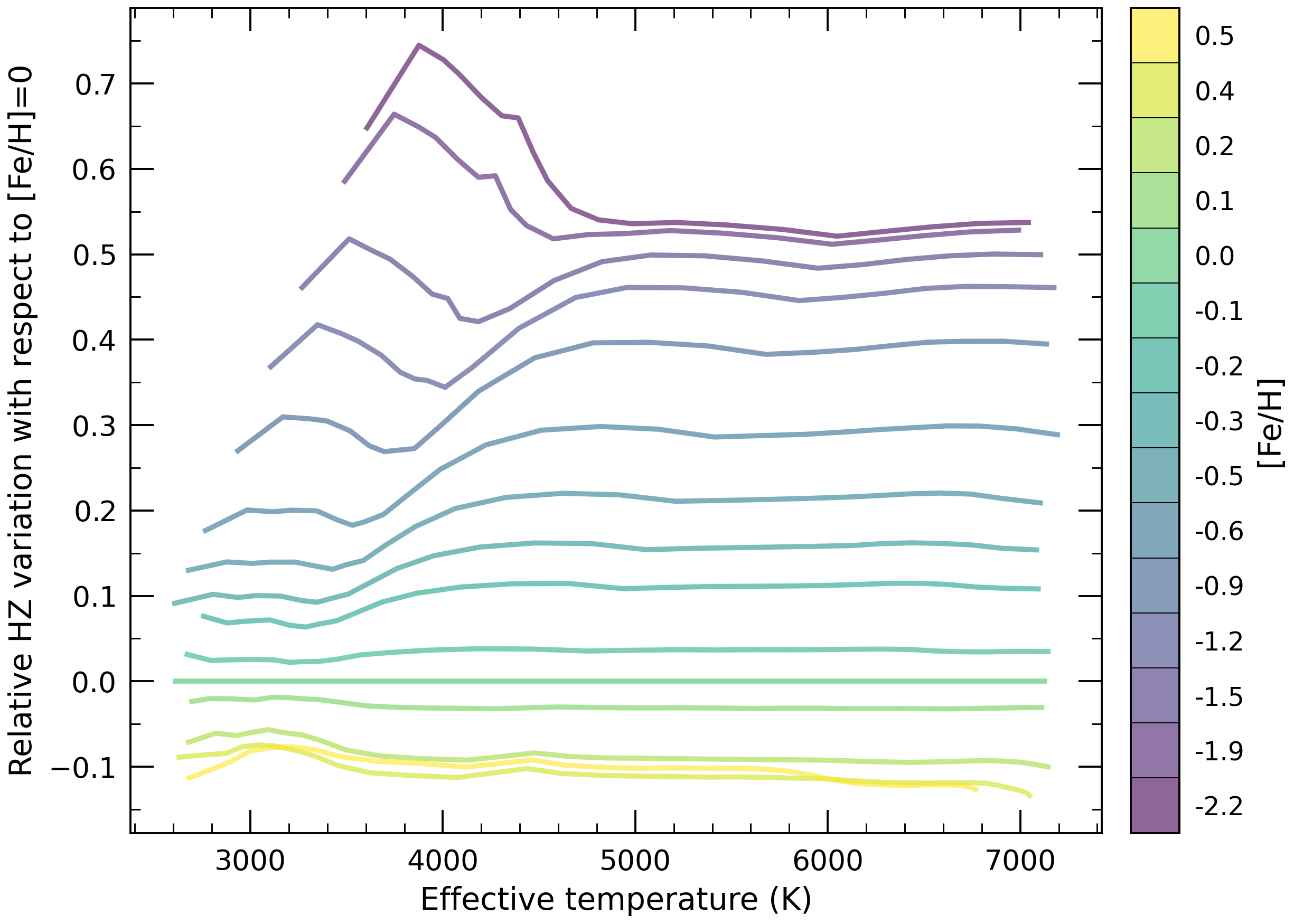}
    \caption{Relative variation of the HZ orbital distance due to stellar [Fe/H] with respect to ${\rm[Fe/H]}=0$, as a function of the stellar effective temperature. Curves are color coded for the stellar [Fe/H], and computed for $1~\gigayr$ old stars.}
    \label{fig:deltaHZ}
\end{figure}
At first, to isolate the intrinsic effect of the stellar spectral type on the planetary atmosphere, we fixed the $\text{H}_2\text{O}$ VMR to the same value for all models. Furthermore, the orbital distance, $d$, is adjusted to keep constant the incident TOA flux, $S_\mathrm{TOA}$. We set $S_\mathrm{TOA}=S_\mathrm{G}$, where $S_\mathrm{G}$ is given by \Cref{eq:kp+13b} for $T_\mathrm{eff}=5800~\kelvin$. The resulting T-P profiles are shown in \Cref{fig:tp_teff} as solid curves. For each profile, the convective region of the atmosphere is highlighted by horizontal shaded areas, color-coded according to $T_\mathrm{eff}$. Overall, the lowermost atmospheric layers above the surface are convective, whereas energy is transported radiatively throughout the rest of the atmosphere.

The inset shows that for the G-type host star (green) the temperature at the surface of the planet is exactly $340~\kelvin$. This occurs because we specifically selected $\mathrm{VMR}\equiv{\mathrm{VMR_{eq}}(5800~\kelvin)}$, so that the planet is at the moist-greenhouse limit and we can use the G-type case as a reference.
Comparing the green profile with the other solid curves reveals that in the radiative region, an earlier (later) stellar spectral type shifts the atmospheric T-P profile toward lower (higher) temperatures with respect to the G-type case, without altering its overall shape. 
The shift in temperature occurs because the spectrum of a hotter star peaks in the visible band, where the atmosphere of the planet is more transparent due to a lower water opacity (see also the bottom panel of \Cref{fig:spectra_cfr}). Consequently, in the radiative region of the atmosphere the heating is less efficient, leading to lower temperatures. 
However, at the convective boundary the temperature gradient steepens, and since the convective boundary occurs at a lower (higher) pressure for earlier (later) spectral types, the resulting surface temperature is ultimately higher (lower).

Yet, to fully explain the trend in \Cref{fig:VMReq_vs_Teff} the planet has to be located at the IHZ. Therefore, while keeping the $\text{H}_2\text{O}$ VMR fixed at $\mathrm{VMR}=0.026$, we adjust the orbital distance so that the $S_\mathrm{TOA}=S_\mathrm{eff}\left(T_\mathrm{eff}\right)$ according to \Cref{eq:kp+13b}. The resulting T-P profiles are represented by the dashed curves in \Cref{fig:tp_teff}. For the G-type star, the dashed and the solid profiles overlap perfectly, as both $S_\mathrm{TOA}$ and VMR are such that the planetary atmosphere is at the moist greenhouse limit. Using the G-type as a reference and comparing the dashed and the solid for each stellar type, we see that for a higher (lower) $T_\mathrm{eff}$ the entire planetary atmosphere - both the radiative and convective regions - is a few kelvins warmer (cooler), hence yielding a higher (lower) surface temperature. This behavior is expected because by varying the TOA flux we are altering the total amount of energy that reaches the planet while keeping the spectral energy distribution constant.

Finally, the inset in \Cref{fig:tp_teff} shows that for a spectral types earlier (later) than G, the near-surface temperature is higher (lower) than $340~\kelvin$. Consequently, for the planet's atmosphere to reach the moist greenhouse limit, a lower (higher) $\text{H}_2\text{O}$ VMR is required.

Ultimately, in our model for planets orbiting at the IHZ of stars with a higher effective temperature, a higher $\text{H}_2\text{O}$ VMR is required to reproduce a surface temperature of $340~\kelvin$.

\section{Results}
\label{sec:results}
In this section we present the results of our analysis. 
We will show that the major impact of stellar metallicity on the HZ location comes from the luminosity, thus we will focus on that. 
We investigate the impact on the effective flux in Sect.~\ref{sec:seff_effect}, where we compare the IHZ distance resulting from the climate model with those presented here.
The analysis is performed for three representative stellar ages: $1~\gigayr$, $5~\gigayr$, and $10~\gigayr$. 
In the main text we discuss the $1~\gigayr$ case, while the results for the other two ages are reported in the Appendix.

\subsection{Applicability range of our analysis}
\label{sec:method_limitations}
For each stellar metallicity, we initially consider masses in the range $\left[0.1-2\right]\Msun$. 
Then, we select a stellar age and identify all the stars in the MS phase, as described in Sect.~\ref{sec:MSidentification}.
As a result, for each specific metallicity and age we find a well defined $T_\mathrm{eff}$ interval for MS stars.
Then, we exclude models with a $T_\mathrm{eff}$ outside of the range of applicability of \Cref{eq:kp+13b}. 
As a consequence, our estimation of the HZ orbital distance is limited to models with $2600~\kelvin\leq{T_\mathrm{eff}}\leq7200~\kelvin$. 

\subsection{Impact of stellar metallicity on the HZ location}
In \Cref{fig:hz_vs_mass} we show the results of our analysis on the HZ around $1~\gigayr$ old MS stars, as described in Section \ref{sec:method}.
Curves are the orbital distance of the IHZ (solid) and the OHZ (dotted) as a function of the stellar mass, and are color-coded according to the host star metallicity (using the [Fe/H] as a proxy). 
For fixed metallicity, both the IHZ and the OHZ orbital distance increase with the stellar mass. At solar metallicity, this was expected from the literature \citep{Kasting+93,Kopparapu+13a}. 
Overall, the effect of a higher metallicity is to move both the IHZ and the OHZ inwards. 
With respect to the solar-metallicity case, for ${\rm[Fe/H]}<0$ the HZ is further out, while for ${\rm[Fe/H]}>0$ is closer to the host star.
Moreover, we find that such difference in the HZ's edges location is less than one order of magnitude for any stellar mass in the range explored here.  
Note that in \Cref{fig:hz_vs_mass} none of the curves cover entirely the mass range ($\left[0.1-2\right]\Msun$). 
There are two main reasons for that. 
First, a lower metallicity reduces the star's lifetime, meaning that stars - conditioned by their mass - might have already evolved past or not yet entered the MS phase (see also \Cref{fig:MSdistribution}). 
Second, as we explained in Sect.~\ref{sec:method_limitations}, stellar models are excluded if their effective temperature falls outside the validity range of \Cref{eq:kp+13b}. 
As an example, in \Cref{fig:hz_vs_feh} we show the orbital distance of the HZ edges for a $1~\gigayr$ old star with $M_\star=1~\Msun$, as a function of the stellar [Fe/H]. Again, for ${\rm[Fe/H]}<0$ the HZ is further away from the star, and closer to it for ${\rm[Fe/H]}>0$.
According to our results, an Earth-like planet orbiting at $1~\au$ would be within the HZ for ${\rm[Fe/H]}\geq-0.3$. 
Interestingly, while the orbit of Venus lies out of the HZ for any [Fe/H] in the explored range, a planet at the orbit of Mars would be in the HZ for ${\rm[Fe/H]}<0$ (around a 1 Gyr-old host star).
\begin{figure*}
    \centering
    \includegraphics[width=\hsize]{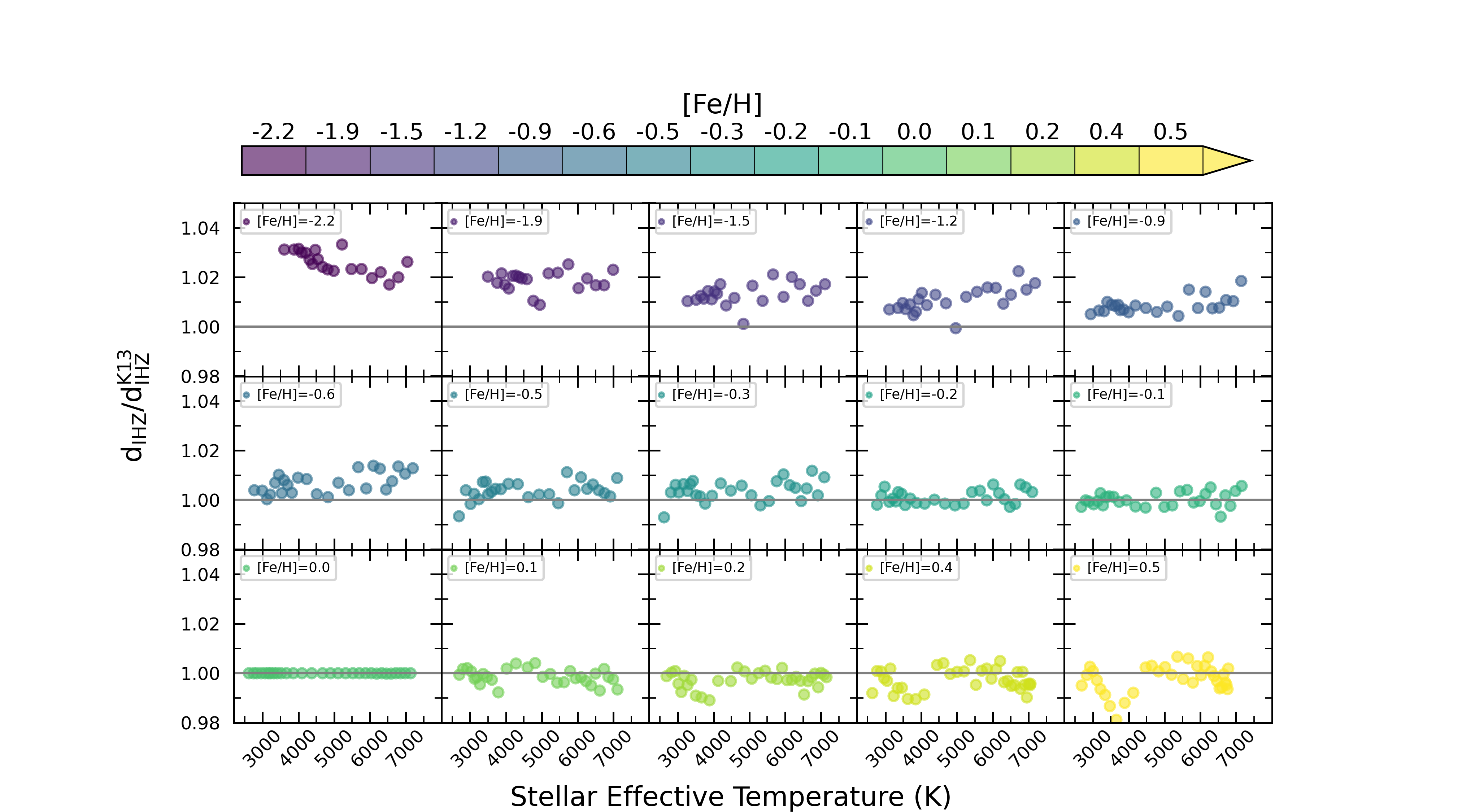}
    \caption{Ratio between the IHZ orbital distance around $1~\gigayr$ old stars, resulting from our climate model, $d_\text{IHZ}$, and the one obtained from \Cref{eq:kp+13a,eq:kp+13b}, $d_\text{IHZ}^\text{K13}$, as a function of the host star's effective temperature. Each panel correspond to a specific [Fe/H], increasing from left to right and color-coded as in \Cref{fig:hz_vs_mass}.}
    \label{fig:ihz_vs_teff}
\end{figure*}
In order to better highlight the effect of stellar metallicity on the HZ, in \Cref{fig:deltaHZ} we show the relative variation of the HZ location with respect to the ${\rm[Fe/H]}=0$ case, as a function of the stellar $T_{\mathrm{eff}}$ and for different [Fe/H]. This is computed as
\begin{equation}
    \dfrac{\Delta{d_\mathrm{HZ}}}{d_\mathrm{HZ}}=\dfrac{d_\mathrm{HZ}\left({\rm[Fe/H]}\right)-d_\mathrm{HZ}\left({\rm[Fe/H]_\odot}\right)}{d_\mathrm{HZ}\left({\rm[Fe/H]_\odot}\right)},
    \label{eq:deltaIHZ}
\end{equation}
where $d_\text{HZ}\left({\rm[Fe/H]}\right)$ and $d_{\mathrm{HZ}}\left({\rm[Fe/H]_\odot}\right)$ are the distance of the HZ around stars with [Fe/H] and ${\rm[Fe/H]_\odot=0}$, respectively. Note that, since here we are just considering the effect of luminosity (and effective temperature) on distances, for a given [Fe/H] both the IHZ and the OHZ are shifted of the same relative amount, hence whether we use the former or the latter in \Cref{eq:deltaIHZ} is equivalent.
We see that $\Delta{d_\mathrm{HZ}}/d_\mathrm{HZ}$ can be positive or negative, depending on the [Fe/H].
For ${\rm[Fe/H]}<0$ the relative difference in the HZ orbital distance is positive, as the HZ is further away than in the solar-metallicity case. 
On the contrary, for ${\rm[Fe/H]}<0$ the relative difference is negative, as the HZ is closer to the host star than at ${\rm[Fe/H]}=0$ (see also \Cref{fig:hz_vs_mass}).
Overall, we see that the  location of the HZ could vary by up to $75\%$ with respect to ${\rm[Fe/H]}=0$. 
In particular, we note that for stars with $-0.2\leq{\rm[Fe/H]}\leq+0.5$ the variation of the HZ is always within $\sim10\%$. 
For ${\rm[Fe/H]}<-0.2$, the HZ variation increases for decreasing [Fe/H].

\section{Impact of Z-dependent effective flux on the IHZ}\label{sec:seff_effect}
In this section we show the results of our procedure described in Sect.~\ref{sec:model_helios}. 
Our aim is to investigate the effect of stellar metallicity on the effective flux at the top of the planet's atmosphere (TOA).
As explained in Sect.~\ref{sec:model_helios}, we focus on the inner edge of the HZ and use a climate model to estimate its orbital distance, $d_\text{IHZ}$, for stars with different mass and metallicity. Then, we compute the effective flux at the planet's TOA from \Cref{eq:kp+13a}. 
We compare the results to what we have shown in the previous section, in order to understand the contribution of $S_\mathrm{eff}$ to the IHZ location at non solar metallicity.

\subsection{Comparison between IHZ distances}\label{sec:compare_dist}
\begin{figure*}
    \centering
    \includegraphics[width=\hsize]{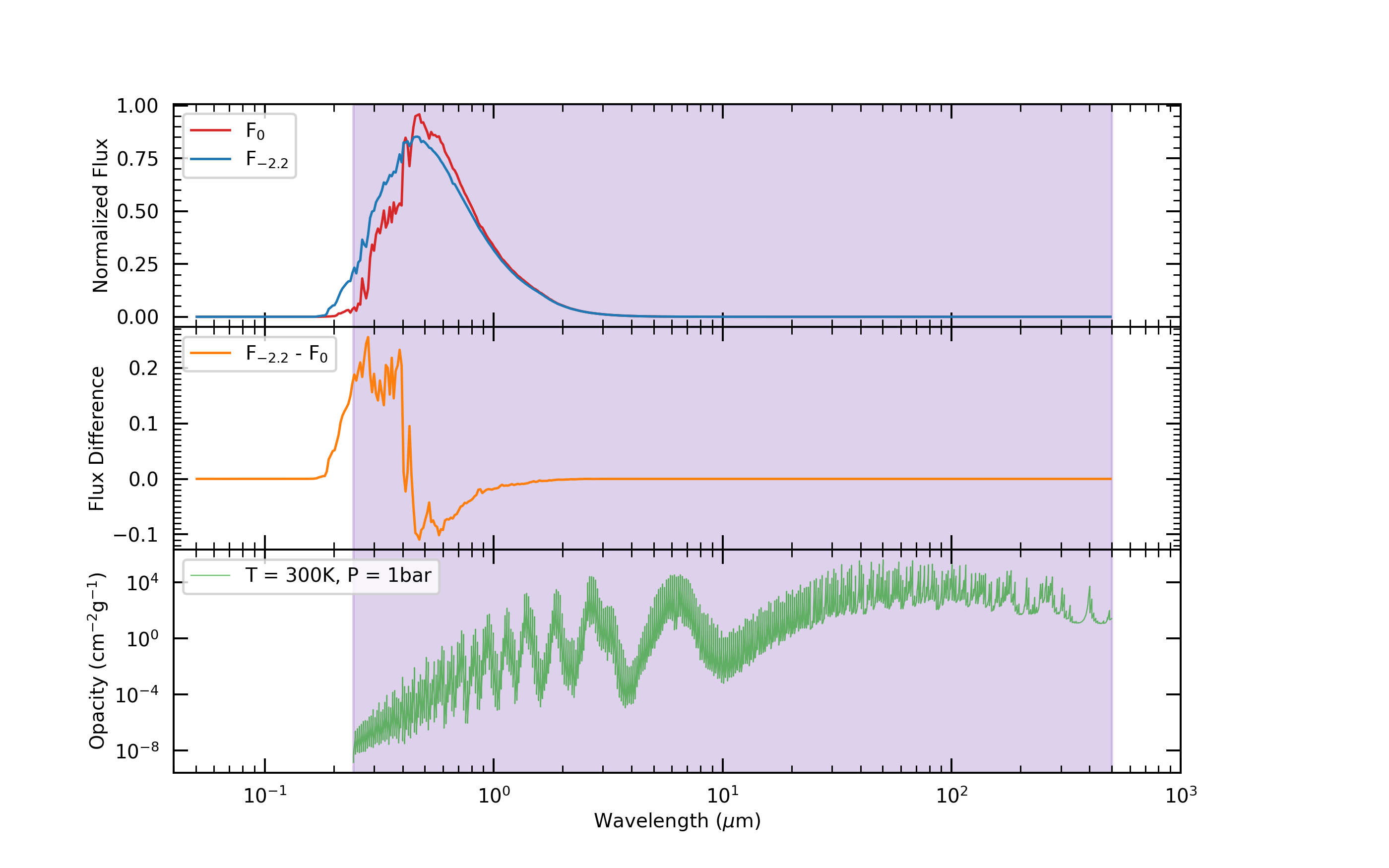}
    \caption{Comparison between synthetic spectra and $\text{H}_2\text{O}$ opacity as a function of wavelength, for two specific reference host star models. \textit{Top}: Normalized synthetic spectra of stars with ${\rm[Fe/H]}=0$ (red) and ${\rm[Fe/H]}=-2.2$ (blu). Both are normalized to $10^{11}\erg~\text{s}^{-1}~\text{cm}^{-2}~\um^{-1}$, have the same $T_{\mathrm{eff}}=5800~\kelvin$, $\log\left(g\right)=4.5$ (red) and $4.7$ (blue) respectively, and are defined between $\lambda_1=0.05~\um$ and $\lambda_2=500~\um$.
    \textit{Middle}: The difference between the two spectra.
    \textit{Bottom}: $\text{H}_2\text{O}$ opacity at $T=300~\kelvin$ and $P=1$ bar, in the spectral range between $0.25~\um$ and $500~\um$ (purple area).}
    \label{fig:spectra_cfr}
\end{figure*}
\begin{figure*}
    \centering
    \includegraphics[width=\hsize]{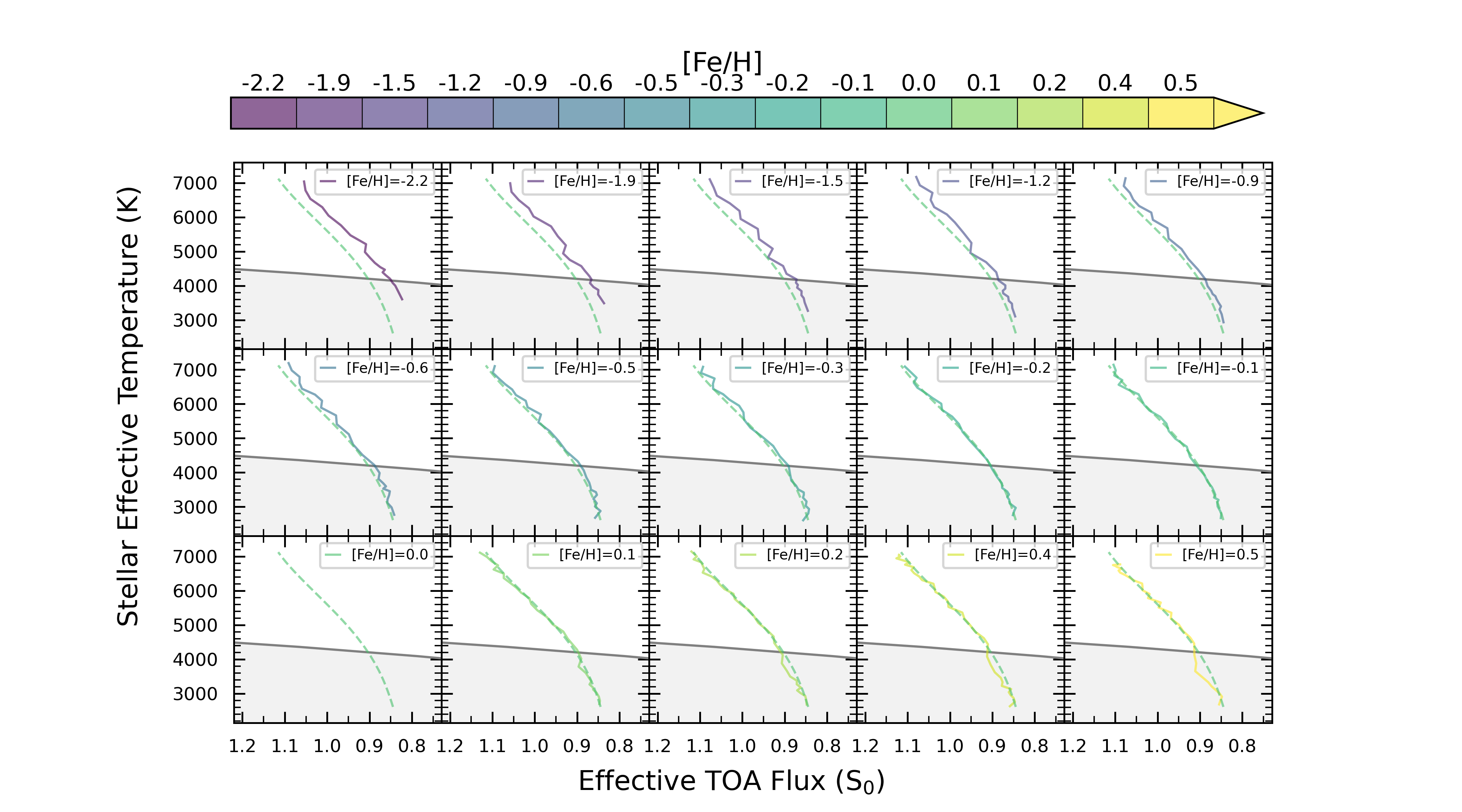}
    \caption{The flux $S_\mathrm{eff}$ at the top of the atmosphere of a planet located at $d=d_\text{IHZ}$ from the host star, as a function of the stellar effective temperature (here on the vertical axis). The flux $S_\mathrm{eff}$ is in units of solar irradiance at the Earth orbit, $S_0$ (see also \cref{tab:solar_data}).  Each panel correspond to a specific [Fe/H], color-coded as in \Cref{fig:hz_vs_mass}. Dashed curve in each panel represent the relation at ${\rm[Fe/H]}=0$ according to \citet{Kopparapu+13a}. The gray solid line is the tidal locking radius around $1~\gigayr$-old stars, as a function of the stellar $T_\mathrm{eff}$, and the shaded area identifies where planet are in synchronous rotation with the host star (see also Sect.~\ref{sec:tidal_locking} for more details).}
    \label{fig:TOAfluxes}
\end{figure*}

We now compare the IHZ orbital distance resulting from our climate model, $d_\text{IHZ}$, with the distance $d_\text{IHZ}^\text{K13}$ obtained from \Cref{eq:kp+13a} by rescaling for metallicity the stellar luminosity and using \Cref{eq:kp+13b} for $S_\mathrm{eff}$ as found by \citet{Kopparapu+13a,Kopparapu+13b} at solar metallicity.
In each panel of \Cref{fig:ihz_vs_teff} we show the ratio $d_\text{IHZ}/d_\text{IHZ}^\text{K13}$ as a function of the stellar $T_{\mathrm{eff}}$, and for increasing stellar [Fe/H] (see labels). 
Each dot corresponds to a host star model with given mass and metallicity, for which we retrieve the $T_\mathrm{eff}$ at 1 Gyr of age from evolutionary tracks. 
In order to highlight the effect of metallicity on $S_\mathrm{eff}$, it is necessary that $d_\text{IHZ}$ and $d_\text{IHZ}^\text{K13}$ refer to the same luminosity. 
As $d_\text{IHZ}$ is determined by the climate model with the stellar spectrum as an input, it is implicitly related to $L_{\rm spec}$ as given by \Cref{eq:lum_integral}. Hence, we calculate $d_\text{IHZ}^\text{K13}$ using $L_\star=L_{\rm spec}$ in \Cref{eq:kp+13a}.

At ${\rm[Fe/H]}=0$ the relative difference is null by definition (see also Section \ref{sec:model_helios}). 
For ${\rm[Fe/H]}\neq0$ the points exhibit a scatter of $\approx1\%-2\%$ around an average value, which is different depending on [Fe/H]. This scatter arises\footnote{We verified that, in our model, a tolerance of $1~\kelvin$ around the moist greenhouse limit corresponds to a $\approx1\%$ variation in orbital distance.} from the convergence criterion adopted in our routine to identify the moist greenhouse limit (see Sect.~\ref{sec:procedure}).
For $-0.2\leq{\rm[Fe/H]}\leq+0.2$ we find $d_\text{IHZ}\approx{d_\text{IHZ}^\text{K13}}$ within the scatter.
For ${\rm[Fe/H]}>+0.2$, while stars with $T_{\mathrm{eff}}\gsim5000~\kelvin$ are homogeneously scattered around unity, the majority of models with $T_{\mathrm{eff}}<5000~\kelvin$ show $d_\text{IHZ}<{d_\text{IHZ}^\text{K13}}$.
Conversely, for ${\rm[Fe/H]}<-0.2$, while increasing their spread, the points tend to move to the upper part of the diagram at all $T_{\mathrm{eff}}$, and the lower the [Fe/H] the higher is the fraction of models with $d_\text{IHZ}/d_\text{IHZ}^\text{K13}>1$. In particular, for ${\rm[Fe/H]}\lsim-1$ we have $d_\text{IHZ}>d_\text{IHZ}^\text{K13}$ at all $T_{\mathrm{eff}}$. 
Thus, according to our findings, neglecting the effect of metallicity on $S_\mathrm{eff}$ for stars with ${\rm[Fe/H]}<-0.2$ leads to underestimating the IHZ location, which is up to $4\%$ further away from the host star.

We attribute this effect to the difference in color introduced by metallicity. Indeed, while $d_\text{IHZ}^\text{K13}$ accounts for the difference in integrated luminosity, it assumes that there is no significant change in the radiative equilibrium state of an atmosphere irradiated by stars of different metallicities. However, this assumption is not valid because metal-poor stars have a stronger ultraviolet (UV) emission with respect to their solar metallicity counterparts.
To highlight this, in the top panel of \Cref{fig:spectra_cfr} we show two spectra\footnote{The $\log{g}$ of each spectrum is obtained by interpolating for stellar masses and radii on the grids predicted by the stellar tracks, at an age of 1 Gyr.} with same $T_{\mathrm{eff}}=5800~\kelvin$ but different metallicity, ${\rm[Fe/H]=-2.2}$ ($F_{-2}\left(\lambda\right)$, blu line) and ${\rm[Fe/H]=0}$ ($F_{0}\left(\lambda\right)$, red). Since we are looking at a color-effect, we normalize both of them to $10^{11}\erg~\text{s}^{-1}~\text{cm}^{-2}~\um^{-1}$ and look for differences in the spectral shape.
In particular, we want to minimize the difference in luminosity with respect to what predicted by stellar tracks, therefore the spectra are computed for $\lambda\in\left[0.05-500\right]\um$ (see also Section \ref{sec:luminosity_error}).
We highlighted in purple the spectral region covered by opacity tables used in \texttt{HELIOS}.
In the middle panel we show the difference $\left(F_{-2}-F_{0}\right)$ as a functions of $\lambda$. We see that $F_{-2}$ is intrinsically stronger between $0.05~\um$ and $0.4~\um$ (the UV band), weaker in the visible (VIS) and the near-infrared (NIR), from $0.4~\um$ up to $\sim2~\um$, and almost the same as $F_{0}$ for $2~\um<\lambda<500~\um$. 
For reference, in the bottom panel we show the H$_{2}$O opacity (for $T=300~\kelvin$ and $P=1~\text{bar}$) as a function of $\lambda$.
In the spectral band between $0.25~\um$ and $0.45~\um$ (where $F_{-2}>F_{0}$) the opacity is several orders of magnitude lower than for $\lambda\geq1~\um$, allowing a higher amount of (UV) radiation to penetrate the atmosphere and reach the planetary surface. This energy is absorbed and re-emitted by the surface at longer wavelengths ($\sim10-20~\um$) where the opacity is much higher, and the heating is more efficient. 
In the VIS between $\sim0.4~\um$ and $0.7~\um$, we see that $F_{-2}\left(\lambda\right)$ is weaker and one would expect the opposite effect. However, the atmosphere is more opaque in the VIS than in the UV (\Cref{fig:spectra_cfr}, bottom panel), so that the heating in  the upper layers of the atmosphere is more efficient, and a minor fraction of radiation in the VIS reaches the surface.
Consequently, at a fixed orbital distance, the temperature at the surface of a planet orbiting a metal-poor star is higher than around its solar-metallicity counterpart, thereby shifting the IHZ to a greater distance. 

Note that, since \texttt{HELIOS} only works where opacity are defined, we are missing the effect of the $\lambda<0.25~\um$ spectral region, where still $F_{-2}\left(\lambda\right)>F_{0}\left(\lambda\right)$. 
Assuming that the opacity decreases for $\lambda<0.25~\um$, by using the full $\left[0.05-500\right]\um$ range we should find the planet to be even hotter, and the IHZ even further away from the star.
We test this by applying again our procedure to $F_{-2}\left(\lambda\right)$, but in the extended spectral range $\left[0.05-500\right]\um$ where we recalculated the $\text{H}_2\text{O}$ opacity.
Including the spectral range between $0.05$ and $0.25~\um$ the resulting orbital distance of the IHZ is higher. Hence, due the additional flux in the $\left[0.05-0.25\right]\um$ spectral range which causes an additional heating of the planetary atmosphere and surface, the moist greenhouse limit condition is reached at even higher distance from the star.
However, this might change if one includes UV absorbing species in the atmospheric chemical composition. 

\subsection{Comparison between IHZ effective fluxes}\label{sec:compare_flux}
The same comparison can be done in terms of the flux at the planetary TOA, $S_\mathrm{eff}$. 
Specifically, we use \Cref{eq:kp+13a} to compute $S_\mathrm{eff}$ for a given stellar $T_{\mathrm{eff}}$ and [Fe/H], using $L_\star=L_{\rm spec}$ and $d_\text{IHZ}$.
In each panel of \Cref{fig:TOAfluxes} we compare the $S_\mathrm{eff}-T_\mathrm{eff}$ relation at the IHZ for non-solar [Fe/H] (see the colorbar) resulting from our model with the one found by \citet{Kopparapu+13a} at solar metallicity (\Cref{eq:kp+13b}).
Across the entire [Fe/H] range, our relation (solid line) exhibits an intrinsic scatter of $\lsim2\%$, making it not as smooth as that of \cite{Kopparapu+13a}. As in the case of orbital distance, this dispersion is induced by the tolerance of our convergence criterion (see Sect.~\ref{sec:compare_dist}, but also Sect.~\ref{sec:procedure}).
Because the stellar luminosity is fixed by the spectrum in each model, the $\lsim1\%$ scatter in orbital distance translates via \Cref{eq:kp+13a} into a $\lsim2\%$ scatter in the incident TOA flux.
Similarly to the orbital distance, for $-0.2\leq{\rm[Fe/H]}\leq+0.2$ our results are comparable, within our intrinsic scatter, to those of \citet{Kopparapu+13a}.
Hence, we conclude that in this [Fe/H] regime the effect of stellar metallicity on $S_\mathrm{eff}$ at the IHZ is negligible.
For ${\rm[Fe/H]}>+0.2$ we find a flux higher than what predicted by \Cref{eq:kp+13b} for stars with $T_{\mathrm{eff}}\lsim4500~\kelvin$, while for higher temperature they are roughly the same.
On the contrary, for ${\rm[Fe/H]}<-0.2$ we find lower IHZ fluxes than \citet{Kopparapu+13a} for the majority of stellar $T_{\mathrm{eff}}$, and the difference among the two cases increases for decreasing [Fe/H]. 
The reason for that is the same as discussed in the previous Section: the atmosphere of an Earth-like planet around a star ${\rm[Fe/H]}\leq-0.2$ enters the moist greenhouse limit at an orbital distance where $S_\mathrm{eff}$ is lower than what predicted at ${\rm[Fe/H]}=0$ by \citet{Kopparapu+13a}.

Finally, the gray solid line in each panel of \Cref{fig:TOAfluxes} represents the tidal locking radius - in terms of the planet's TOA flux - as a function of the stellar $T_\mathrm{eff}$ (see also \Cref{eq:TL_radius}). The relation is the same in all panels, since this is a gravitational effect which depends on the stellar mass, and not on the [Fe/H]. 
Planets orbiting within a star's tidal locking radius (i.e., that populates the part of the effective temperature-flux space below the tidal locking curve) are expected to be in synchronous rotation with the host star, and therefore to have a rotation period much longer than one day. In a slow rotating planet atmospheric circulation might be inefficient, and clouds could accumulate in the substellar point, increasing the planetary albedo and triggering a negative feedback effect which stabilizes the climate (see also Sect.~\ref{sec:3dmodels} for a more detailed discussion).
Accounting for this effect with 3-D general circulation models yields the IHZ of stars with $T_\mathrm{eff}\lsim4100~\kelvin$ to be at a orbital distance smaller than what predicted by 1-D climate models \citep{Kopparapu+16,Wolf+17}. Therefore, the low-temperature tail of the $S_\mathrm{eff}-T_\mathrm{eff}$ relation resulting from our model might not be very realistic, and a 3-D climate model should be employed for IHZ calculations in this $T_\mathrm{eff}$ regime. 

\subsection{Consistency check of stellar luminosity} 
\label{sec:luminosity_error}
\begin{figure}
    \centering
    \includegraphics[width=\hsize]{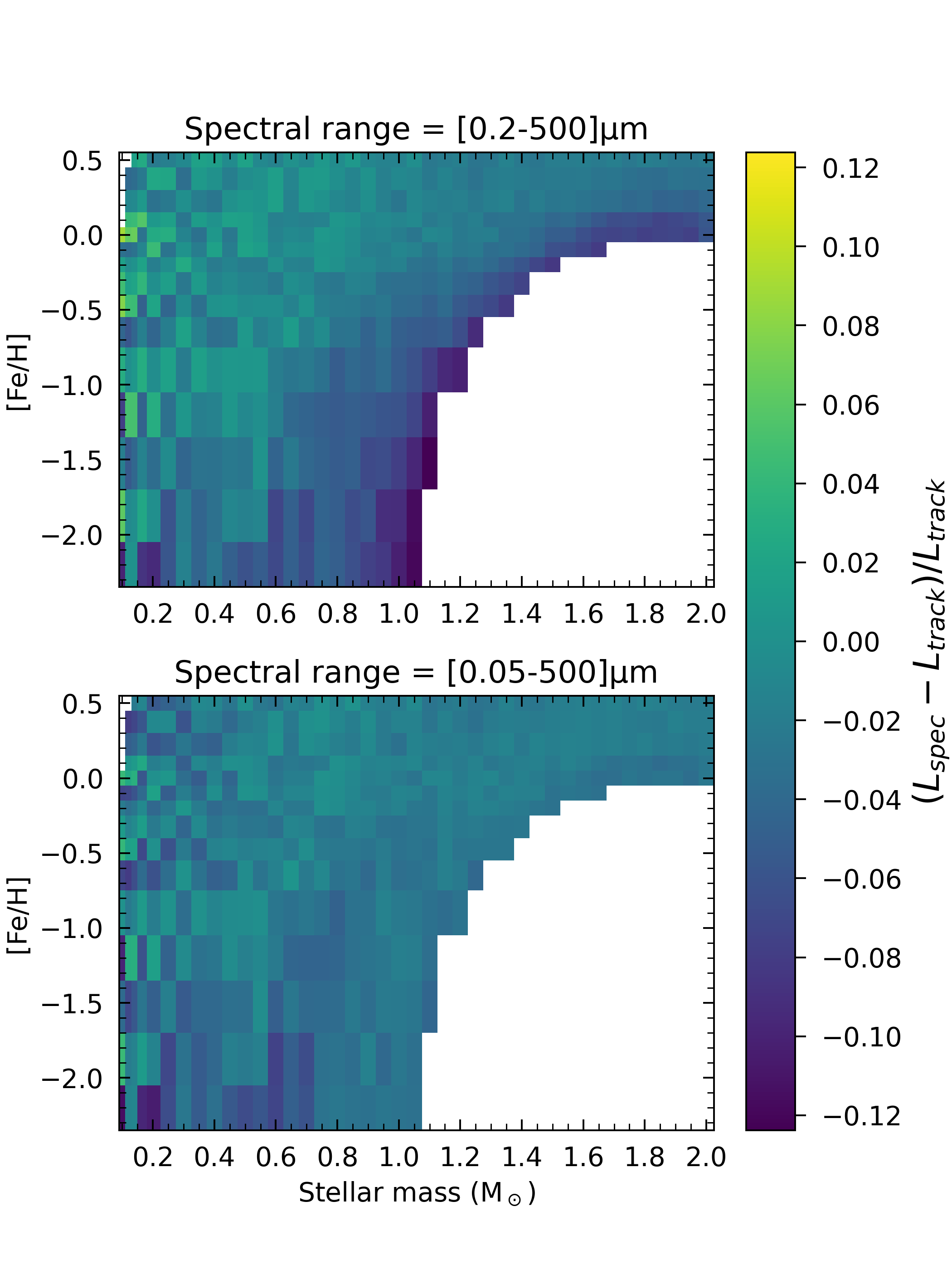}
    \caption{Map of the relative difference between $L_\text{track}$ and $L_\text{spec}$, for all the models with $2600~\kelvin\leq{T_\mathrm{eff}}\leq7200~\kelvin$ included in this work.}
    \label{fig:lum_err}
\end{figure}
Both the comparisons in Sect.~\ref{sec:compare_dist} and~\ref{sec:compare_flux} are done using $L_\star=L_\text{spec}$, i.e. the luminosity given by \Cref{eq:lum_integral} as the integral of the spectrum, $F_\lambda$. 
In turn, this is defined by the stellar parameters as predicted by evolutionary tracks at a given age, when they also predict that $L_\star=L_\text{track}$. Hence, one would expect to be $L_{\rm spec}=L_{\rm track}$, within numerical uncertainties.
However, we find that for the majority of the models considered in this work, there is a discrepancy between $L_{\rm spec}$ and $L_{\rm track}$. 
This is relevant, because the incident flux per unit wavelength at the top of the planetary atmosphere is proportional to $F_\lambda$ (hence $L_\text{spec}$) scaled by the geometrical dilution factor $\left(R_\star/d\right)^2$, where $R_\star$ is the stellar radius and $d$ the planet's orbital distance.

To quantify this discrepancy, we consider the relative difference in predicted luminosity
\begin{equation}
    \dfrac{\Delta{L_\star}}{L_\star}=\dfrac{L_{\rm spec}-L_{\rm track}}{L_{\rm track}}\,,
    \label{eq:lum_err}
\end{equation}
and map it in \Cref{fig:lum_err} for 1 Gyr old models with different $M_\star$ and [Fe/H]. 
Here, $L_{\rm spec}$ is computed with \Cref{eq:lum_integral}, where we used $\lambda_{1}=0.25~\um$ in the top and $\lambda_{1}=0.05~\um$ in the bottom panel, while in both is $\lambda_{2}=500~\um$.
Note that the spectral range of the top panel is the same adopted for \texttt{HELIOS} opacity tables. 
The white region in both maps concerns those models with $T_\mathrm{eff}$ out of the applicability range of \Cref{eq:kp+13b}, and for which $\Delta{L_\star}/L_\star$ is not calculated.
We note that the extension of this region progressively increases for decreasing metallicity. 
This is because metal-poor stars are hotter than their metal-rich counterparts of the same mass, hence the stellar mass corresponding to the maximum allowed $T_{\mathrm{eff}}$ decreases with decreasing [Fe/H]. 

From the top panel of \Cref{fig:lum_err}, we see that for $M_\star\leq0.8~\Msun$ and down to ${\rm[Fe/H]}\sim-2$ we have $-0.02\lsim\Delta{L_\star}/L_\star\lsim-0.02$, with the exception of very few isolated very low-mass ($M_\star\leq0.15~\Msun$) models.
Moreover, for increasing stellar mass $\Delta{L_\star}/L_\star$ becomes more negative, especially at low metallicity. In this two regimes, we have that $-0.12\lsim\Delta{L_\star}/L_\star\lsim-0.10$.
However, this behavior is absent in the bottom panel. Here, the spectral range also include wavelengths in $0.05~\um\leq\lambda\leq0.25~\um$, thus accounting for a significant part of the UV band in the spectrum. 
Indeed, the high-energy emission in stars increases for both increasing stellar mass and decreasing metallicity. 
Therefore, for the most massive stellar models and in particular at low metallicity, excluding wavelengths between $\lambda=0.05~\um$ (the lowest value in the original PHOENIX wavelength grid) and $\lambda=0.25~\um$, means loosing a non-negligible part of the bolometric luminosity, possibly up to $\sim10\%$. 
We expect that, at the zeroth order, this would translate in a correction factor for $d_\text{HZ}$, i.e. an underestimate of $10\%$ of the true luminosity will result in a few percent underestimate of $d_\text{HZ}$ (\Cref{eq:kp+13a}). 

From this consistency check, we conclude that for a specific model, in order to minimize the difference between the luminosity predicted by PARSEC evolutionary tracks, and the one associated to the spectrum generated for the same model from the PHOENIX library, the widest possible wavelength range should be included. 

\section{Discussion}\label{sec:discussion}
We now discuss our results and their implications. 
First, we discuss how our work takes place among other studies where the effect of stellar metallicity on the HZ has been discussed. Moreover, we compare the results of our 1-D model with those from 3-D climate models. Then, we fully exploit stellar evolutionary track to study the effect of stellar metallicity on the evolution of the habitable zone. Moreover, for all the models we compute the 4 Gyr continuous habitable zone, and discuss our findings also accounting for tidal locking.
\begin{figure*}
    \centering
    \includegraphics[width=\hsize]{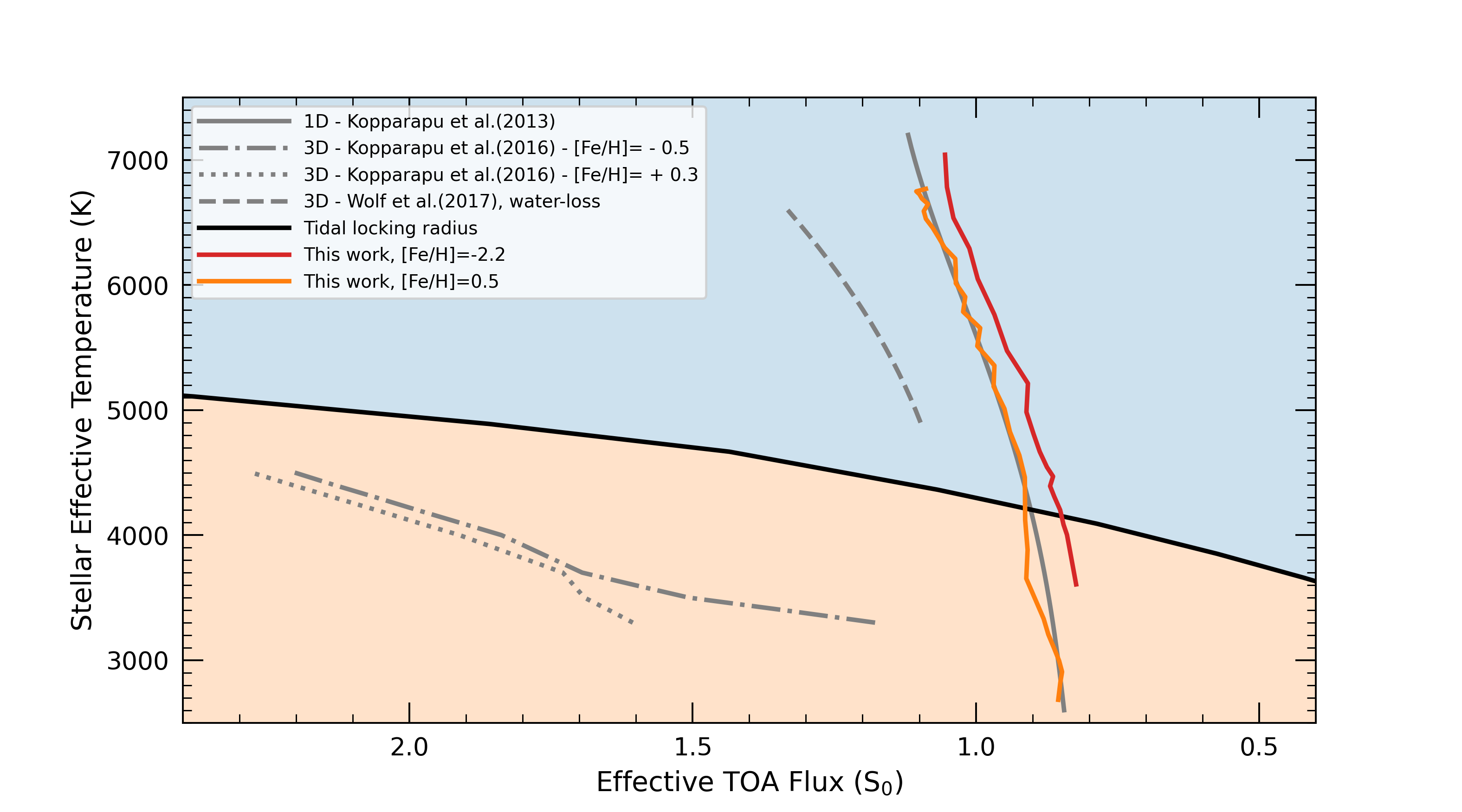}
    \caption{Comparison between $S_\mathrm{eff}-T_\mathrm{eff}$ relation at the IHZ resulting of our 1-D forward climate model (orange and red solid lines) and those from 3-D models in the literature (dashed, dotted, and dashed-dotted, see the legend for references).
    The solid black line represents the tidal locking radius. Planets in the light orange shaded region are in synchronous rotation with their host star, while planets in the light blue shaded region are not.}
    \label{fig:TOAfluxes_3Dcomparison}
\end{figure*}
\subsection{Comparison with the literature}
The effect of stellar metallicity on the HZ has been discussed in the literature. However, this was done only for a few values of stellar mass and metallicity, and often relying on HZ prescriptions that are based on the planet’s equilibrium temperature, rather than on a climate model that accounts for the greenhouse effect of the atmosphere. In particular, \citet{Young+12} consider only the case of $M=1~\Msun$ with different oxygen abundance ratios in the stellar composition, without actually varying the total stellar metallicity. On the other hand, \citet{DanchiLopez13} consider $M=1,\,1.5,\,2~\Msun$ and $Z=0.0001$, $0.001$, $0.017$, $0.04$, $0.07$, while \cite{Valle+14} explore stellar masses between $0.7~\Msun$ and $1.1~\Msun$ with a $0.05~\Msun$ step, and metallicity between $0.005$ and $0.04$ with a $0.005$ step. Finally, in \citet{Gallet+17} they adopt a mass grid between $0.2~\Msun$ and $2~\Msun$ with a step of $0.1~\Msun$, but only 3 values of non-solar metallicities.

Moreover, in both \citet{DanchiLopez13} and \citet{Valle+14}  the HZ is modeled as the orbital region where the planet’s equilibrium temperature falls into the allowed range of temperature (i.e., where $269~\kelvin\leq T_\mathrm{eq}\leq169~\kelvin$), assuming a constant planetary albedo. Since they lack a climate model, their HZ prescription does not self-consistently account for variations in the host star’s spectrum - driven by stellar metallicity - and how they alter the balance between heating and cooling in the planetary atmosphere.

With respect to the aforementioned studies, in this work we provide homogeneous HZ estimations for wider and denser grids of stellar mass ($0.1~\Msun\leq{M}\leq2.0~\Msun$, with a mass resolution of $0.02~\Msun$ for $0.1~\Msun\leq{M}\leq0.2~\Msun$, and $0.05~\Msun$ elsewhere) and metallicity ($0.0001\leq{Z}\leq0.06$, with 14 values of metallicity).
Moreover, we introduce a 1-D forward climate modeling approach to tackle the IHZ problem. This approach ensures radiative-convective equilibrium while accounting consistently for the greenhouse effect of the planetary atmosphere. In this work, we adopted a simplified ``equivalent $\text{H}_2\text{O}$ VMR''. Future work will generalize this model to implement more realistic and self-consistent water abundance profiles throughout the atmosphere.

To our knowledge, this is the first time that forward climate modeling is used to: i) estimate the IHZ for such a large grid of stellar masses and metallicity, and ii) compare its results with those from a prescription derived assuming solar metallicity. In particular, we explore the impact of stellar metallicity on the relation between the stellar effective temperature ($T_\mathrm{eff}$) and the flux at the top of the atmosphere of a planet ($S_\mathrm{eff}$) located at the IHZ. We assess whether and how much such relation deviates from the one found by \citet{Kopparapu+13a} at the moist-greenhouse limit. Note in fact that the use of \Cref{eq:kp+13b}, which is obtained for solar metallicity, implicitly assumes that the distance and extent of the HZ depend on the host star's $L$ and $T_\mathrm{eff}$, without accounting for the different spectral distribution of the stellar emission driven by metallicity. Here, we aimed at disentangling the effect of the stellar spectral distribution from that of $L$ and $T_\mathrm{eff}$ on the IHZ location. We derive the IHZ orbital distance for a wide range of stellar masses and metallicity, and show that the corresponding $S_\mathrm{eff}-T_\mathrm{eff}$ relations is basically the same as the one found by \citet{Kopparapu+13a,Kopparapu+13b} for ${\rm[Fe/H]}>-0.5$, while it shifts towards higher fluxes around stars with ${\rm[Fe/H]}<-0.5$.

\begin{figure*}
    \centering
    \includegraphics[width=\hsize]{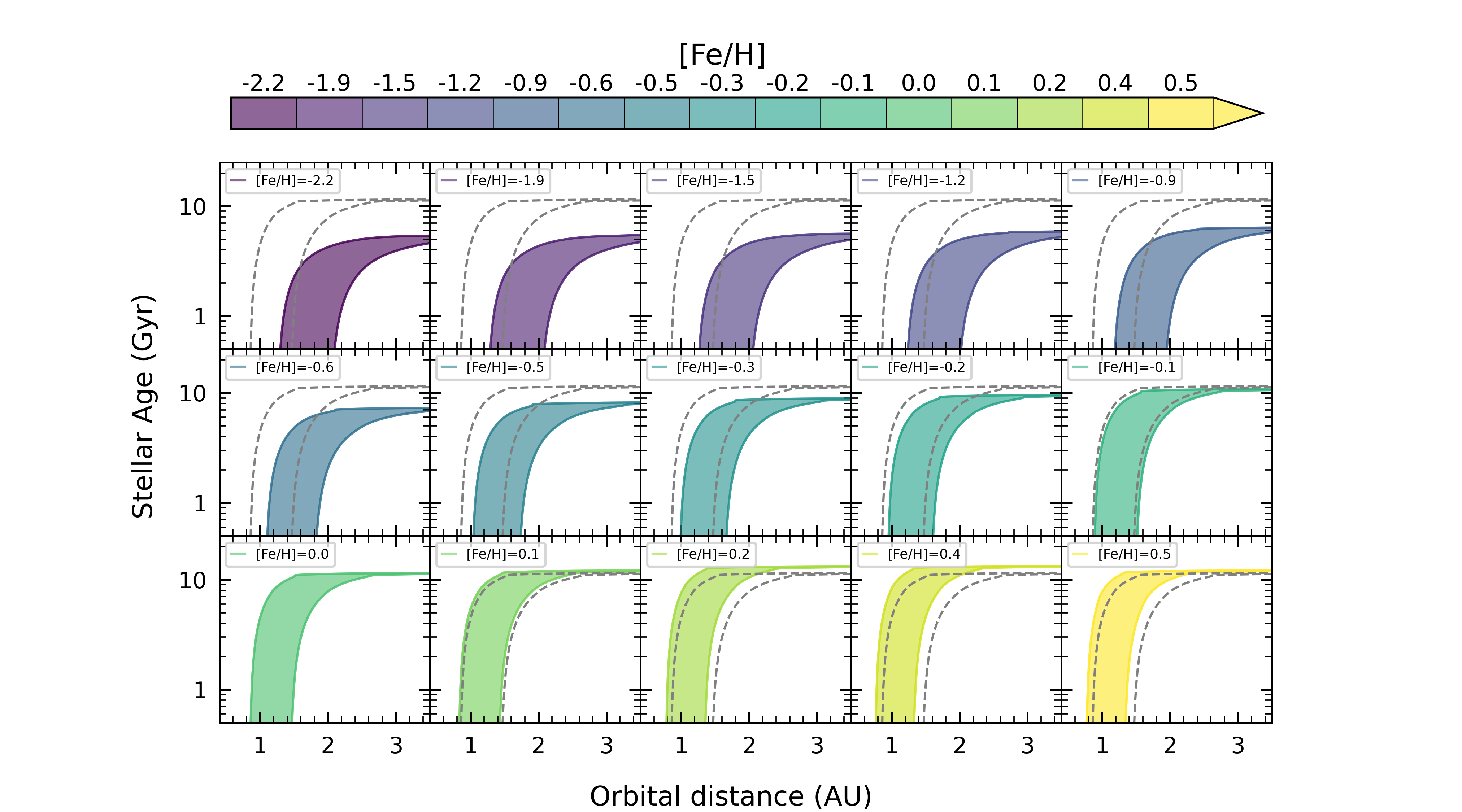}
    \caption{Evolution of the HZ around a $1~\Msun$ star, color coded for different stellar [Fe/H] (see the colorbar). The inner and the outer edge of the HZ are calculated with \Cref{eq:kp+13a,eq:kp+13b}, using the stellar luminosity and effective temperature as predicted by the PARSEC stellar evolutionary tracks. Dashed curves in each panel are the ${\rm[Fe/H]}=0$ case as a comparison.}
    \label{fig:hz_evolution}
\end{figure*}

\subsection{Comparison with 3-D climate models}\label{sec:3dmodels}
Studies of the IHZ employing 3-D climate models have shown that the main effect of general atmospheric circulation is that a planet’s atmosphere reaches the moist greenhouse limit at higher stellar fluxes than those estimated by 1-D models \citep[e.g.,][]{Kopparapu+16,Wolf+17}.
However, the intensity of this effect depends on whether the IHZ is located - or not - beyond the tidal locking radius. In fact, planets orbiting within the tidal locking radius are expected to be in synchronous rotation with their host star, leading to a significantly slowed rotation rate.
As a consequence, atmospheric circulation on these planets becomes inefficient, and dense cloud layers accumulate, particularly  in the substellar region. This produces a negative feedback on the planet's climate: planetary albedo increases, cooling the atmosphere down to the surface, stabilizing the climate against thermal runaway, thus shifting the IHZ to higher fluxes \citep{Yang+13}. 
Moreover, because these planets are in synchronous rotation, larger orbital distances correspond to slower rotation rates, thereby strengthening this negative feedback process \citep{Yang+14,Kopparapu+16}.

In \Cref{fig:TOAfluxes_3Dcomparison} we compare the $S_\mathrm{eff}-T_\mathrm{eff}$ relation at the IHZ resulting from our 1-D model\footnote{As explained in Sects.~\ref{sec:compare_dist} and~\ref{sec:compare_flux}, the scatter in our relations arises from the $1~\kelvin$ tolerance of the convergence criterion used to identify the moist greenhouse limit.} in the most metal-poor (${\rm[Fe/H]}=-2.2$) and most metal-rich (${\rm[Fe/H]}=+0.5$) case, with those from the 3-D models of \citet{Wolf+17} and \citet{Kopparapu+16}. 
For $4900~\kelvin\leq T_\mathrm{eff}\leq6600~\kelvin$, 3-D models shift the IHZ to $\sim10-20\%$ higher stellar fluxes than those predicted by 1-D models. On the other hand, while at high [Fe/H] we find approximately the same relation as the 1-D model by \citet{Kopparapu+13a}, the relation shifts towards lower effective TOA fluxes at [Fe/H]$=-2.2$. This is quite interesting, as 3-D models with roughly solar metallicity moves such relation in the opposite direction, thus potentially compensating for the effects of lower metallicities.

On the other hand, when $T_\mathrm{eff}\lsim4200~\kelvin$ both our 1-D models and those of \citet{Kopparapu+13a} find that the IHZ of stars lies within the tidal locking radius, shown in \Cref{fig:TOAfluxes_3Dcomparison} as black solid curve\footnote{This curve is obtained using \Cref{eq:TL_radius} for 1 Gyr-old stars. We checked that the tidal locking radius relation does not substantially change during the MS phase.}.
Accounting for the effects of synchronous rotation on the planet's climate, we see in \Cref{fig:TOAfluxes_3Dcomparison} that 3-D models find an IHZ that is shifted to fluxes up to $2-2.5$ times higher than predicted by 1-D models, with a much steeper dependence on $T_\mathrm{eff}$.
Moreover, we note in \Cref{fig:TOAfluxes_3Dcomparison} that the IHZ relation predicted by 3-D models in the low metallicity scenario lies at a lower flux than in the high metallicity case, which is in agreement with our findings (and 1-D climate models in general), although they are biased towards lower stellar fluxes.

\subsection{Habitable zone evolution}
In Sect.~\ref{sec:seff_effect} we show that, according to our climate model, the atmospheric response of a planet to different stellar metallicities leads to only a few percent variation of the IHZ relative to the solar-metallicity case. 
This effect is about one order of magnitude smaller than the variation arising from the dependence of stellar luminosity and effective temperature from metallicity (see also Sect.~\ref{sec:results}).
Therefore, throughout the following discussion, we neglect the effect of stellar metallicity on $S_\mathrm{eff}$, and compute it using \Cref{eq:kp+13b}, adopting the parametrization of \citet{Kopparapu+13a,Kopparapu+13b} for ${\rm[Fe/H]}=0$.
\begin{figure*}
    \centering
    \includegraphics[width=\hsize]{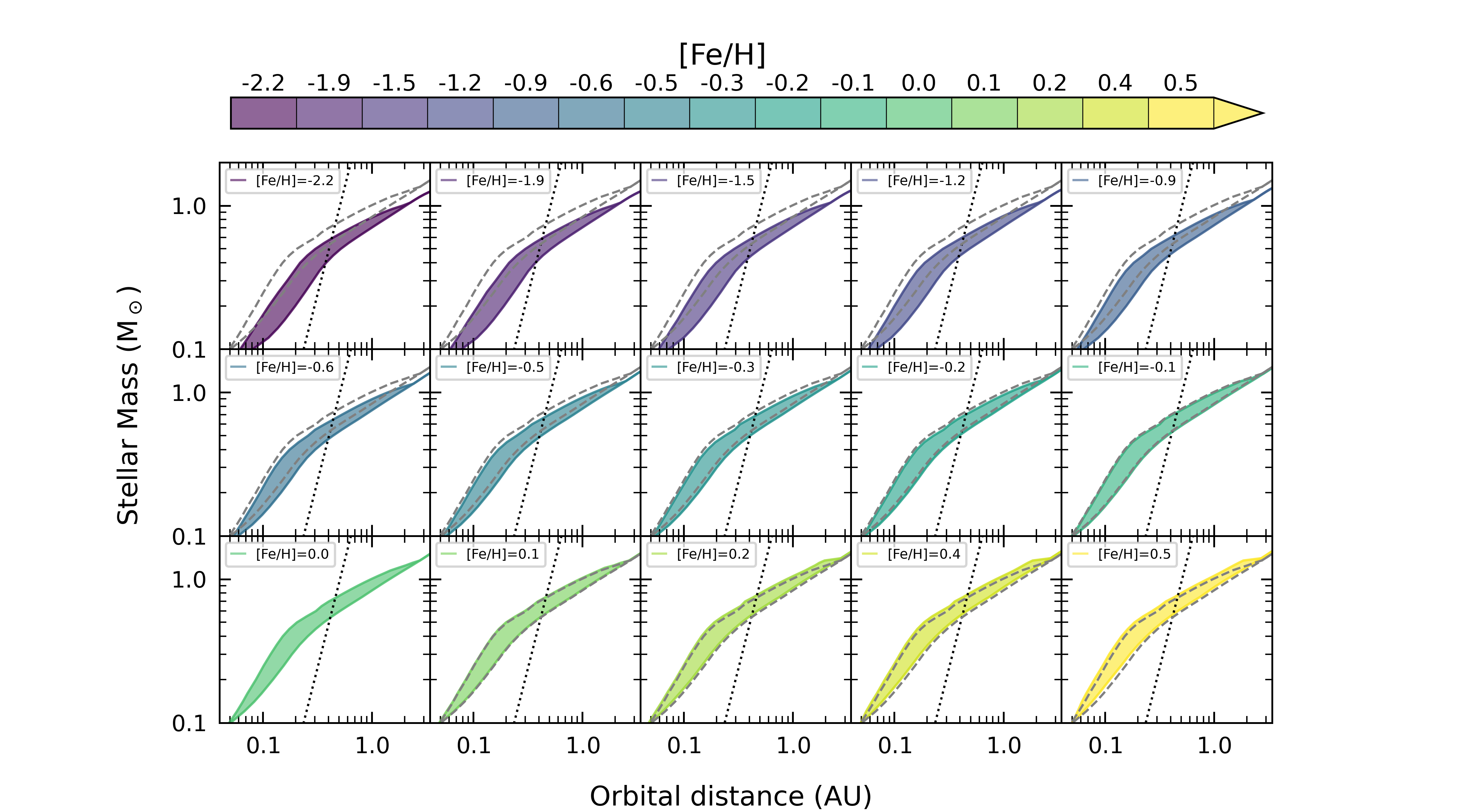}
    \caption{The continuous HZ over $4~\gigayr$, as a function of the stellar mass and color coded for different stellar [Fe/H] (see the colorbar). The CHZ is computed as the set of orbits that remain within the HZ over the first $4~\gigayr$ of stellar evolution. In each panel, the dashed curve is the ${\rm[Fe/H]}=0$ case as a comparison, while the dotted line is the tidal locking radius after a time $4~\gigayr$, as a function of the stellar mass.}
    \label{fig:chz}
\end{figure*}

We now consider the evolution of $L_\star$ and $T_\mathrm{eff}$ as predicted by the stellar tracks, and use \Cref{eq:kp+13a,eq:kp+13b} to study the evolution of the HZ.
For the coefficients in \Cref{eq:kp+13b} we used the values reported in \citet{Kopparapu+13b} at the moist greenhouse limit for the IHZ, and at the maximum greenhouse limit for the OHZ.
In \Cref{fig:hz_evolution} we show the evolution of the HZ around a $1~\Msun$ star for different [Fe/H], as a function of the stellar age (on the vertical axis). For reference, the dashed curves are the HZ edges at solar metallicity. 
Overall, for a given [Fe/H] the HZ follows the evolution of the host star. 
As both the stellar luminosity and effective temperature increase (see for example \Cref{fig:solarZ_calibration}) the HZ edges move outward in time. 

During the first billion of years of the star's life the HZ shifts less than $0.1~\au$. However, as the star approaches the post MS phase, both edges of the HZ rapidly move outward by $\approx0.5~\au$, or even more.
We note that stellar metallicity has three main effects on the HZ evolution.
First, the more metal-poor (metal-rich) a star is with respect to the Sun, the further away (closer) is located the HZ. 
Second, for decreasing [Fe/H] the stellar lifetimes are shorter, and the HZ evolves faster. 
In particular, during the evolution between $500~\megayr$ and $4~\gigayr$ of age of a star with ${\rm[Fe/H]}\simeq-1$, the HZ moves outwards by $25\%$, but it takes $25\%$ less time for the same percentage change in HZ around a star with ${\rm[Fe/H]}\simeq-2$.
Third, interestingly the HZ gets wider for ${\rm[Fe/H]<0}$.
For example at $1~\gigayr$ of age, for ${\rm[Fe/H]=0}$ the HZ is $\approx0.5~\au$ wide, while it is almost $2$ times wider at ${\rm[Fe/H]\simeq-2}$, including orbits between $1.3~\au$ and $2.1~\au$.

\subsection{Continuous habitable zone}
The continuous HZ (CHZ) is the orbital range where the planet remains habitable for a certain amount of time $\Delta{t}$ \citep[e.g.][]{Kasting+93,Kopparapu+13a}. Typically, the CHZ is evaluated for $\Delta{t}=4~\gigayr$, in order to account for the evolutionary timescale of life on Earth \citep[e.g.][]{Betts+18}.
In \Cref{fig:chz} we show the CHZ as a function of the stellar mass and for different [Fe/H]. 
For each stellar model, we computed the CHZ as the orbital range including the minimum and the maximum orbits that are within the HZ over the first $4~\gigayr$ of the star's MS phase. 
As well as for the HZ, the CHZ is located further away from the star for ${\rm[Fe/H]}<0$, and closer to it for ${\rm[Fe/H]}>0$.
Moreover, for each [Fe/H] there exists a critical stellar mass above which the CHZ is null. 
For instance, the CHZ is null for $M_\star\geq1.4~\Msun$ at ${\rm[Fe/H]}=0$, $M_\star\geq1~\Msun$ at ${\rm[Fe/H]}\simeq-1$, and $M_\star\geq1~\Msun$ for ${\rm[Fe/H]}\simeq-2$. 
This is a natural consequence of the faster HZ evolution of metal-poor stars. 
Furthermore, we note that the CHZ of stars with $M_\star\lsim0.5~\Msun$ is wider for decreasing [Fe/H]. 

\subsection{Tidally locked planets}\label{sec:tidal_locking}
A planet orbiting at a distance $d$ from a star with mass $M_\star$ develops a synchronous rotation due to tidal locking in a time \citep{Guillot+96,Hidalgo+25}
\begin{equation}
\tau\approx Q\left(\dfrac{R_p^3}{GM_p}\right)\omega_p\left(\dfrac{M_p}{M_\star}\right)^{2}\left(\dfrac{d}{R_p}\right)^{6}
\label{eq:TL_timescale}
\end{equation}
where $Q$ is the tidal dissipation factor, $G$ is the gravitational constant, and $M_p$, $R_{p}$, and $\omega_p$ are the mass, the radius, and the initial rotation rate of the planet, respectively. For an Earth-like planet we use $M_p=M_\oplus=5.972\x10^{27}~{\rm kg}$, $R_p=R_\oplus=6.378\x10^6\meter$, $\omega_p=\omega_\oplus=7.2722\x10^{-5}~{\rm rad~s^{-1}}$. 
The present day Earth has $Q\sim13$ \citep{Williams+78,Hubbard84}, but it was probably larger in the past, otherwise it would be inconsistent with the evolution of the Earth-Moon system \citep{Burns86,Barnes17}. Here we follow \citet{Kasting+93} and use $Q=100$, which is of the order of the value evaluated for Mars \citep{Pou+22}.
Thus, from \Cref{eq:TL_timescale} we find that after a time $\tau=4~\gigayr$ any planet within
\begin{equation}
d_{\rm TL}\approx0.51~\left(\dfrac{\tau}{4~\gigayr}\right)^{1/6}\left(\dfrac{M_\star}{\Msun}\right)^{1/3}~\au
\label{eq:TL_radius}
\end{equation}
has become tidally locked. 

We use this relation for the tidal locking radius in \Cref{fig:TOAfluxes}, in \Cref{fig:TOAfluxes_3Dcomparison}, and in each panel of \Cref{fig:chz} where the dotted lines represent $d_{\rm TL}$ as a function of the stellar mass. 
We see that for a given [Fe/H], whether the CHZ is within the tidal locking radius depends on the stellar mass. 
The intersections of the inner (outer) edge of the CHZ with $d_{\rm TL}$ identifies the minimum mass, $M_2$ ($M_1$), for which the CHZ is entirely (partially) beyond $d_{\rm TL}$.
The CHZ of stars with $M_\star\leq{M_1}$ includes only tidally locked orbits, while for $M_1\leq{M_\star}\leq{M_2}$ only the inner part of the CHZ is at $d<d_{\rm TL}$, the extension of which is smaller for higher stellar mass.
Finally, for $M_\star>M_2$ all CHZ orbits are beyond $d_{\rm TL}$ at $4~\gigayr$ of age.

We find that $M_1$ and $M_2$ depend on [Fe/H].
At solar metallicity and for a 4 Gyr old CHZ $M_1\approx0.55~\Msun$ and $M_2\approx0.75~\Msun$, and they vary of $\pm0.05~\Msun$ in the range $-0.5\leq{\rm[Fe/H]}\leq+0.5$. Then, we find $M_{1}\approx0.45~\Msun$ and $M_{2}\approx0.65~\Msun$ at ${\rm[Fe/H]}\sim-1$, and $M_{1}\approx0.4~\Msun$ and $M_{2}\approx0.6~\Msun$ at ${\rm[Fe/H]}\sim-2$. 
Overall, $M_1$ and $M_2$ decrease with stellar metallicity. This would result in a higher probability to find non-tidally locked planets in the CHZ of low-metallicity M dwarfs.
We note here that [Fe/H] is not always a good proxy for metallicity, as for example it has been shown by \citet{Ciabattini+25} for ${\rm[Fe/H]}<-2$ stars in ultra-faint dwarf galaxies.

\section{Conclusions}
\label{sec:conclusions}
In this work we explore the impact of stellar metallicity on the habitable zone (HZ) of a star. 
We investigate grids of stellar evolutionary tracks for masses in $0.1~\Msun\leq{M_\star}\leq2~\Msun$ and absolute metallicities in $0.0001\leq{Z_\star}\leq0.06$. 
For each host star, we retrieve the physical properties at selected ages within the MS phase (1, 5, and 10 Gyr), and compute the orbital distance of the inner (IHZ) and the outer (OHZ) edge of the HZ. 
To do so, we exploit the parametric equation provided by \citet{Kopparapu+13a}, for the effective flux at the top of the planet's atmosphere ($S_\mathrm{eff}$) as a function of the host star's effective temperature ($T_\mathrm{eff}$). 
We adopted the moist greenhouse limit for the IHZ, and the maximum greenhouse limit for the OHZ. 

We find that both the IHZ and OHZ orbital distances increase with stellar mass, for all the metallicity values explored here. 
Overall, the effect of a higher stellar metallicity is to move the HZ inward.
In the subsolar metallicity regime, the HZ is located up to $75\%$ further away from the host star, depending on its metallicity and mass. 
Conversely, for stars with supersolar metallicity the HZ shift inward is always $\leq10\%$. 
According to our results, an Earth-like planet orbiting at $1~\au$ from a 1 Gyr old $1~\Msun$ star would be within the HZ for ${\rm[Fe/H]}\geq-0.3$. The same planet but at the orbit of Mars, would be within the HZ only if ${\rm[Fe/H]}<0$.

Furthermore, we explore whether stellar metallicity might have a significative impact also on the relation between the host star's $T_\mathrm{eff}$ and the effective flux at the top of the atmosphere of a planet located at the IHZ. To do so, we develop a new forward climate modeling technique and use a climate model to find the IHZ location for different stellar mass and metallicity. 
To do this, we assume an Earth-mass and radius planet with a $\text{CO}_2$-$\text{H}_2\text{O}$-$\text{N}_2$ atmosphere, and use the 1-D radiative-convective code \texttt{HELIOS} to find the equilibrium for the atmosphere at the moist greenhouse limit. 
By comparing with our previous results we find that the variation in the IHZ location due to the impact of the host star's metallicity on the relation between $S_\mathrm{eff}$ and $T_\mathrm{eff}$ is always less or equal to $4\%$. 
Since the luminosity-driven shift of the IHZ due to metallicity is typically one order of magnitude higher, we conclude that the impact of metallicity on $S_\mathrm{eff}$ can be safely neglected, unless one considers the borderline scenario in which the planet is located extremely close to the IHZ.

Then, we fully exploit stellar evolutionary tracks to study the evolution of the HZ for different stellar metallicity. 
We find that, throughout the entire stellar lifetime, the HZ of stars with subsolar (supersolar) metallicity (i) is located further away from (closer to) the host, (ii) evolves on shorter (longer) timescales as a consequence of the faster (slower) stellar evolution, (iii) gets wider around metal-poor stars.

Finally, by computing the continuous HZ over the first $4~\gigayr$ of stellar lifetime, and comparing with the tidal locking radius at the same age, we find that the minimum stellar mass for which orbits within the continuous HZ are beyond the tidal locking radius, decreases for decreasing stellar metallicity. 
This implies that the probability to find planets within the continuous HZ of M dwarfs and that are not in synchronous rotation with the host star, might be higher at lower metallicity, providing exciting prospects for new searches for exoplanets around metal-poor stars.

\begin{acknowledgements}
The authors want to thank the anonymous referee and the editor for their very constructive comments that have certainly improved this manuscript. 
S.C. would like to thank Lapo Querci for all the valuable and fruitful discussions on this work.
S.C. and S.S. acknowledge support by the European Research Council (ERC) Starting Grant NEFERTITI H2020/804240 (PI: Salvadori). L.T. is partly supported by the Italian Ministero dell’Istruzione, Università e Ricerca through the grant Progetti Premiali 2012-iALMA (CUP C52I13000140001), and the ERC via the ERC Synergy Grant ECOGAL (grant 855130).
\end{acknowledgements}

\bibliographystyle{aa}
\bibliography{mybib}

\begin{appendix}
\twocolumn
\nolinenumbers
\section{Results at different ages}
In this appendix, we present the results of our analysis for stellar ages of $5~\gigayr$ and $10~\gigayr$.

\begin{figure}[ht!]
    \centering
    \includegraphics[width=\hsize]{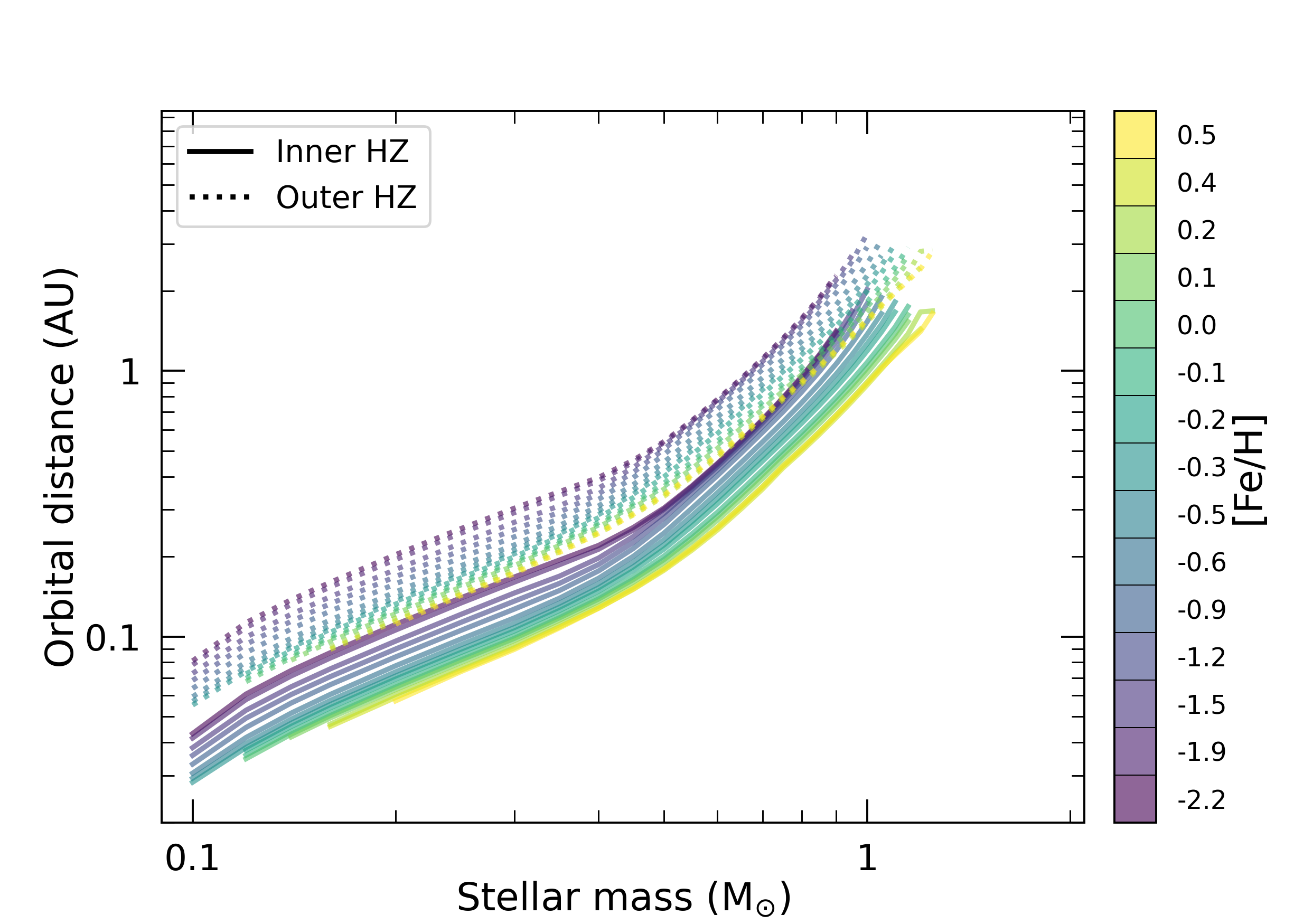}
    \caption{Same as \cref{fig:hz_vs_mass}, but for 5 Gyr old MS stars.}
    \label{fig:appx_hz_vs_mass_age5}
\end{figure}

\begin{figure}[ht!]
    \centering
    \includegraphics[width=\hsize]{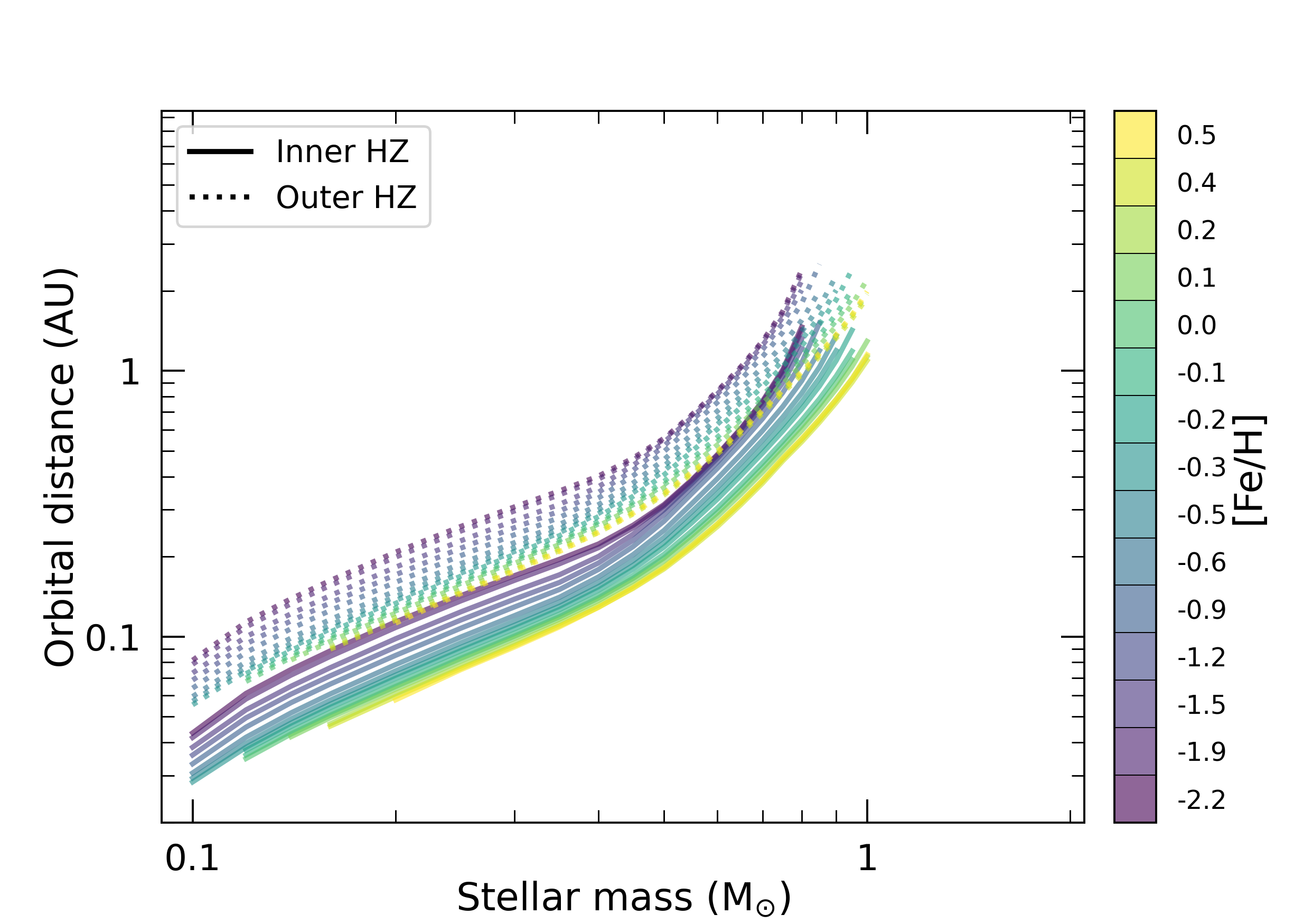}
    \caption{Same as \cref{fig:hz_vs_mass}, but for 10 Gyr old MS stars.}
    \label{fig:appx_hz_vs_mass_age10}
\end{figure}

\Cref{fig:appx_hz_vs_mass_age5,fig:appx_hz_vs_mass_age10} show the orbital distance of the inner (solid) and outer (dashed) edges of the HZ as a function of stellar mass for stars with ages of of $5~\gigayr$ and $10~\gigayr$. 
Compared with \Cref{fig:hz_vs_mass}, we find that for $M_\star\lsim0.8~\Msun$ the HZ location remains essentially unchanged at all metallicities. In contrast, for of $5$ Gyr-old stars with $M_\star\sim(0.9$--$1.3)~\Msun$, depending on metallicity, the HZ shifts outward as the stars approach the end of the MS phase and their luminosity ($L_\star$) and effective temperature ($T_\mathrm{eff}$) increase. 
For $M_\star\gsim1.2~\Msun$, the HZ is no longer computed because stars of these masses have already evolved off the MS by this age.
A similar trend is seen in \Cref{fig:appx_hz_vs_mass_age10} for stars with an age of $10~\gigayr$, although the transition occurs at slightly lower stellar masses.

\begin{figure}[ht!]
    \centering
    \includegraphics[width=\hsize]{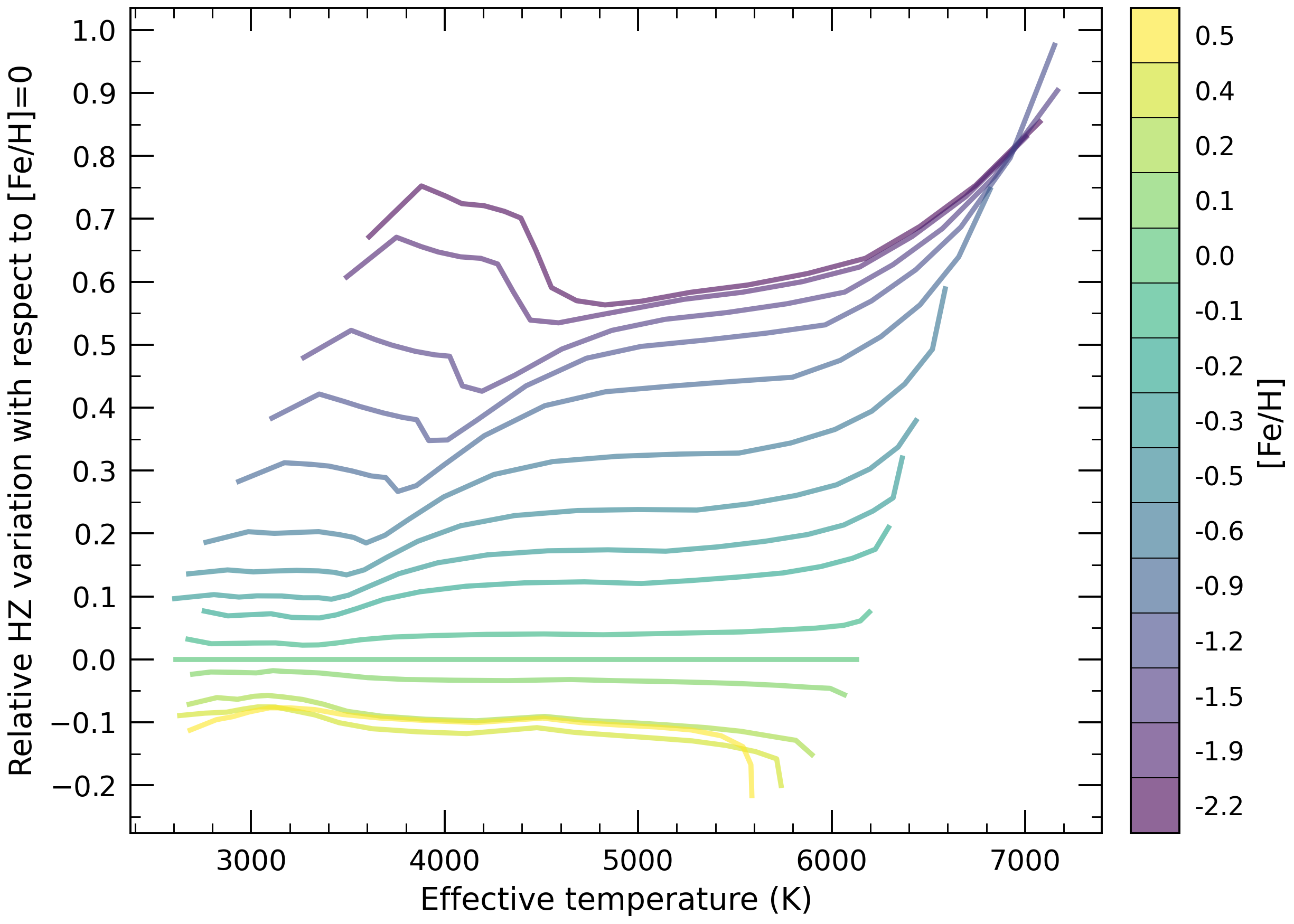}
    \caption{Same as \cref{fig:deltaHZ}, but for 5 Gyr old MS stars.}
    \label{fig:appx_deltahz_age5}
\end{figure}

\begin{figure}[ht!]
    \centering
    \includegraphics[width=\hsize]{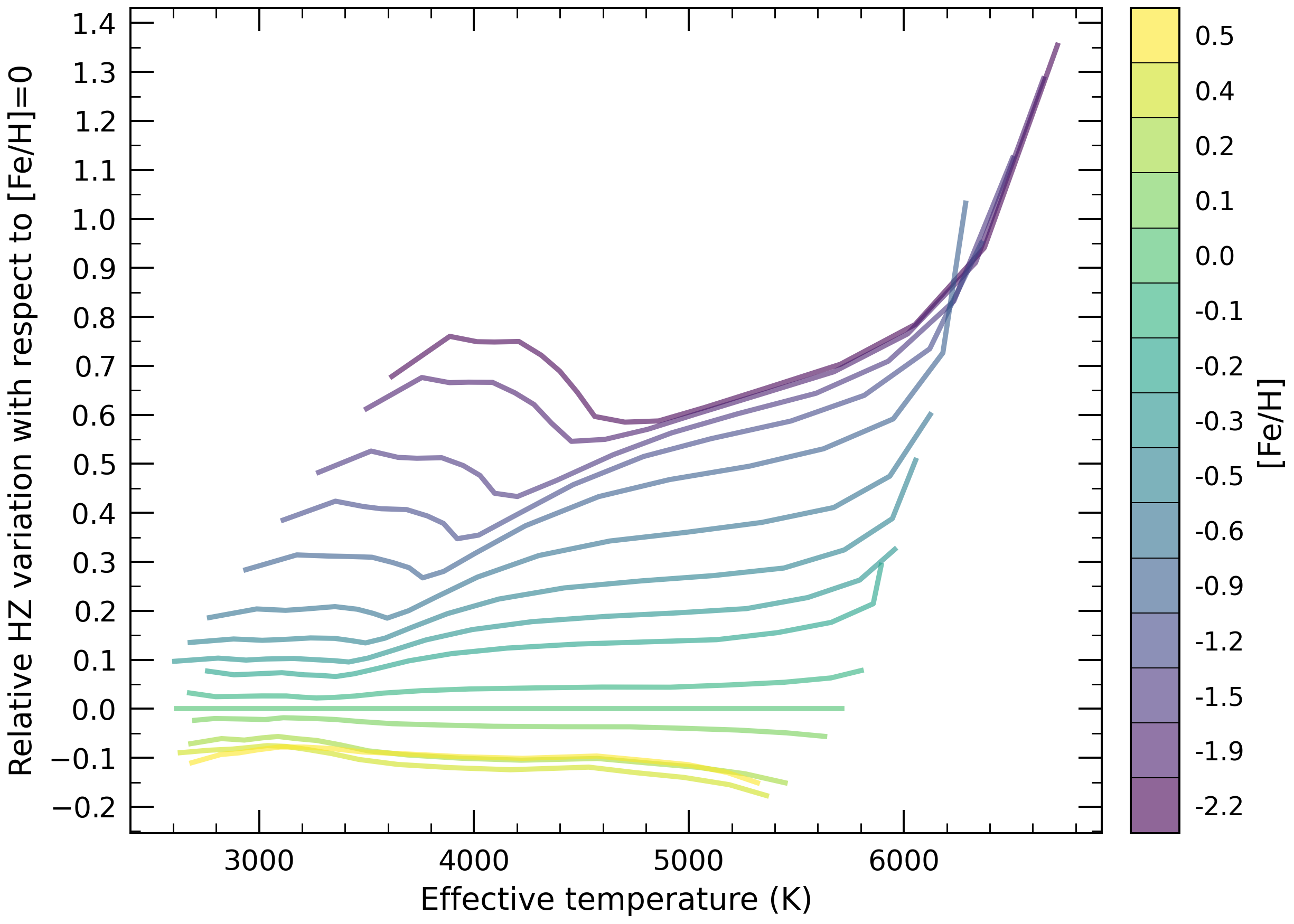}
    \caption{Same as \cref{fig:deltaHZ}, but for 10 Gyr old MS stars.}
    \label{fig:appx_deltahz_age10}
\end{figure}

More massive stars evolve more rapidly and, as they approach the end of the MS phase, their increasing $L_\star$ and $T_\mathrm{eff}$ (see, for example, \Cref{fig:solarZ_calibration}) drive the HZ to larger orbital distances.
This behavior is also evident in \Cref{fig:appx_deltahz_age5,fig:appx_deltahz_age10}, which show that at later stellar ages the hottest stars exhibit increasingly large HZ variations. This effect becomes more pronounces at lower metallicities.


\FloatBarrier
\clearpage

\end{appendix}
\end{document}